\documentclass[12pt]{article}
\usepackage[a4paper,tmargin=2cm,bmargin=2cm,lmargin=2cm,rmargin=2cm]{geometry}
\usepackage[T1]{fontenc}
\usepackage[utf8]{inputenc}
\usepackage{times}
\usepackage{xcolor}

\usepackage[english]{babel}

\usepackage{tikzfeynman}
\usepackage{amsmath}
\usepackage{amsfonts}
\usepackage{amssymb}
\usepackage{amsfonts}
\usepackage{graphicx}
\usepackage{float}

\usepackage{booktabs}
\usepackage{array}
\usepackage{makecell}
\usepackage{xcolor}
\usepackage{todonotes}
\usepackage{float}

\usepackage[colorlinks=true,
            citecolor=blue,
            linkcolor=blue,
            urlcolor=blue]{hyperref}
\usepackage{cleveref}

\newcommand{\nn}{\nonumber}
\newcommand{\eq}[1]{(\ref{#1})}
\newcommand{\Eq}[1]{Eq.~(\ref{#1})}
\newcommand{\be}{\begin{equation}}
\newcommand{\ee}{\end{equation}}

\newcommand{\fig}[2]{\includegraphics[width=#1\columnwidth]{./#2}}

\begin{document}

\title{\bf\Large Five-loop renormalization of the tensor $\varphi^3$ model}
\author{\bf\normalsize Loran Ts. Adzhemyan${}^{1}$, Diana A. Davletbaeva${}^{1,2}$, Mikhail V. Kompaniets${}^{1,3}$, Kay J\"org Wiese${}^{4}$}
\date{\footnotesize {$^{1}$} Saint Petersburg State University, 7/9 Universitetskaya nab., St. Petersburg, 199034, Russian Federation\\
{{${}^2$}Petersburg Nuclear Physics Institute named by B.P.Konstantinov of NRC ``Kurchatov Institute'', mkr. Orlova roshcha 1, Gatchina, Leningradskaya oblast, 188300, Russian Federation}\\
{${}^3$BLTP, Joint Institute for Nuclear Research, Dubna, Moscow Region, 141980,  Russian Federation}\\
{$^{4}$}CNRS-Laboratoire de Physique de l'Ecole Normale Sup\'erieure, PSL Research University, Sorbonne Universit\'e, Universit\'e Paris Cit\'e, 24 rue Lhomond, 75005 Paris, France.
% \\
% \bf \today,  \jobname.tex, compilation \input{\jobname.counter}
}

\maketitle

\begin{abstract}
\noindent
We obtain the 5-loop renormalization group functions for a cubic theory containing both a vector and a tensor field. Applications are  spin glasses, including the  Nishimori line, and measurement phase transitions for the critical and non-critical Ising model. For measurements, the expansion is in powers of $\sqrt{6-d}$. Multi-fractal exponents are given to 3-loop order. The available coefficients do not  allow us to reliably  estimate  critical exponents.
\end{abstract}

\section{Introduction}
\label{s:intro}
{
This paper considers renormalization of  the replica field theory with action
\cite{LeDoussalHarris1988,LeDoussalHarris1989}
}\footnote{We use the same normalizations as Ref.~\cite{WieseDasNahum2026}, with a unique symbol $\Phi$ for both fields $\phi,\Phi$ there. Ref.~\cite{LeDoussalHarris1989} uses twice our quadratic terms upon replacing $M,Q$ there to $\Phi$ here.}
{
\begin{equation}
\begin{aligned}
S_{\mathrm{initial}} =\int_x 
&\frac{1}{2}\sum_{\alpha}
\left[
(\nabla \Phi_\alpha)^2
+r_{1,0}\Phi_\alpha^2
\right]
+
\frac{1}{2}\sum_{\alpha<\beta}
\left[
(\nabla \Phi_{\alpha\beta})^2
+r_{2,0}\Phi_{\alpha\beta}^2
\right]
\\&
+
\lambda_{1,0}
\sum_{\alpha<\beta}
\Phi_\alpha\Phi_\beta\Phi_{\alpha\beta}
+
\lambda_{2,0}
\sum_{\alpha<\beta<\gamma}
\Phi_{\alpha\beta}\Phi_{\beta\gamma}\Phi_{\alpha\gamma}.
\end{aligned}
\label{eq:S_initial}
\end{equation}
It contains two different fields: 
a one-index field $\Phi_\alpha$, $\alpha=1,\ldots,n$, and a two-index field  $\Phi_{\alpha\beta}$ defined for $1\le \alpha<\beta\le n$.
}
\footnote{  
In Ref.~\cite{WieseDasNahum2026}, an action equivalent
to ours for perturbative calculations was used: $
{S}_{\mathrm{initial}}
={}\int 
\frac1{2} \sum_{\alpha=1}^n \Big[ (\nabla \Phi_{\alpha})^2 + r_{1,0} \Phi_\alpha^2 \Big]
+
\frac1{4} \sum_{\alpha,\beta=1}^n \Big[ (\nabla \Phi_{\alpha\beta})^2 + r_{2,0} \Phi_{\alpha\beta}^2 \Big]
\nn+ \frac{\lambda_{1,0}}{2} \sum_{\alpha,\beta=1}^n \Phi_{\alpha} \Phi_{\beta} \Phi_{\alpha \beta}
+
\frac{\lambda_{2,0}}{6} \sum_{\alpha,\beta,\gamma=1}^n \Phi_{\alpha \beta}\Phi_{\beta\gamma}\Phi_{\gamma \alpha },
$ with the constraint $\Phi_{\alpha\alpha}=0$.
In this formulation, the functional integration is restricted
to the independent off-diagonal components of the tensor field.}

Its upper critical dimension is $d=6$.
Depending on how many replicas $n$ are used,  it describes three different physical situations:
For ${n\to0}$ and $\lambda_1=0$ it is the field theory for  an Ising spin glass; for $\lambda_1=\lambda_2$ one obtains its multicritical {Nishimori} point    \cite{ChenLubensky1977,LeDoussalHarris1988,LeDoussalHarris1989}.
For ${n\to1}$ it describes the Bayesian (or measurement) phase transition of the critical Ising model \cite{NahumJacobsen2025,PutzGarrattNishimoriTrebstZhu2026,WieseDasNahum2026}.

We compute the renormalization-group (RG) functions of the theory (\ref{eq:S_initial}) to five-loop order, for arbitrary~$n$. We establish that 
 in the latter two cases the critical point lies on the line ${\lambda_1=\lambda_2}$. There, $\Phi_\alpha$ and $\Phi_{\alpha\beta}$ combine into a single ${(n+1)\times(n+1)}$ matrix field, and the replica symmetry ${\mathbb{Z}_2^n\rtimes S_n}$ is enlarged to ${\mathbb{Z}_2^n\rtimes S_{n+1}}$ \cite{LeDoussalHarris1988,LeDoussalHarris1989,WieseDasNahum2026}. In the discussion of the literature we use the convention $d=6-\epsilon$, since it is the one used in earlier studies. The present work, however, is performed in $d = 6 - 2\varepsilon$ as is more common for multi-loop calculations~\cite{KompanietsPikelner2021}. The two conventions are related by \(\epsilon=2\varepsilon\). Let us consider the two physically relevant situations.

\paragraph{Spin glasses ($n\to 0$).}
While the {Edwards-Anderson} model \cite{EdwardsAnderson1975} and its mean-field version \cite{SherringtonKirkpatrick1975} have been studied for half a century, their low-temperature phase remains  debated, between {Parisi}'s replica-symmetry breaking approach \cite{Parisi1979,Parisi1980c,MezardParisiVirasoroBook,DeDominicisGiardina2006}, and the droplet picture \cite{FisherHuse1986,FisherHuse1988}. The spin-glass transition itself can be modeled by a cubic theory for the {Edwards-Anderson} order parameter $\Phi_{\alpha\beta}$, i.e.\ by Eq.~(\ref{eq:S_initial}) with ${\lambda_1=0}$, in the limit ${n\to0}$. Harris, Lubensky and Chen established that its upper critical dimension is six, and computed the exponents to first order in ${\epsilon=6-d}$ \cite{HarrisLubenskyChen1976}.
In three dimensions, the transition is well established numerically \cite{HasenbuschPelissettoVicari2008}.

When the random couplings have a nonzero mean, the magnetization $\Phi_\alpha$ is a second order parameter, and couples to $\Phi_{\alpha\beta}$ via the term proportional to $\lambda_1$.
Chen and Lubensky \cite{ChenLubensky1977} studied the theory (\ref{eq:S_initial}) at one-loop order, and found a multicritical point where the paramagnetic, ferromagnetic and spin-glass phases meet.
They observed that at this point both fields have the same anomalous dimension, ${\eta=-\epsilon/3}$.
The explanation was later given by  {Nishimori} \cite{Nishimori1980,Nishimori1981}, see also \cite{GeorgesHanselLeDoussalBouchaud1985,Nishimori2001}:
on the {Nishimori} line in the temperature--disorder plane, the disorder effectively changes the number of replicas from $n=0$ to $n=1$. As a consequence, many quantities can be computed exactly.

Le Doussal and Harris \cite{LeDoussalHarris1988} showed that the multicritical point lies on this line,
and that in the replica field theory the gauge symmetry becomes the enlarged symmetry exchanging $\Phi_\alpha$ with components of $\Phi_{\alpha\beta}$, i.e.\ the line ${\lambda_1=\lambda_2}$.
At 1-loop order and for $n\to0$, 
this line is attractive under RG; as a consequence, also models without a microscopic {Nishimori} line flow to the same fixed point \cite{LeDoussalHarris1988,LeDoussalHarris1989}. 
RG calculations were extended to 2-loop order in \cite{WieseDasNahum2026}, and to 5-loop order here.

Comparing to numerical simulations is not straightforward, as different groups propose distinct theories, with different RG equations and different physical interpretations. From the perspective of replica-symmetry breaking (RSB), it is natural to decompose the overlap field $\Phi _{\alpha\beta}$ into a replica-symmetric constant, and  a traceless part. This decomposition is also relevant for the (disorder-free) $Q$-state Potts model, where 
an exact mapping from the lattice to the field theory established \cite{WieseJacobsen2024} that the longitudinal part  $\sum_{\alpha} \Phi_{\alpha}$ remains massive, while the traceless vector $\Phi_{\alpha}-\frac1Q \sum_\beta\Phi_{\beta}$ can be tuned to criticality. Similar structures  were found in spin glasses \cite{PimentelTemesvariDe-Dominicis2002} when  expanding around a replica symmetric fixed point.  
The ensuing symmetric traceless replica-overlap field $Q_{\alpha \beta}$ is again a building block of a field theory with cubic vertices. A typical action used in the literature are \cite{CharbonneauYaida2017}
\be
S = \int_x \sum_{\alpha, \beta=1}^n \frac12 \Big(\nabla Q_{\alpha\beta})^2 + \frac{g_1}6 \sum_{\alpha,\beta} Q_{\alpha \beta}^3 + \frac{g_2}6 \sum_{\alpha,\beta,\gamma=1}^n Q_{\alpha \beta}  Q_{ \beta\gamma}  Q_{\gamma \alpha }
\ee
{The replicon field $Q_{\alpha\beta}$ is symmetric and satisfies $Q_{\alpha\alpha}=0$ and $\sum_\beta Q_{\alpha\beta}=0$ for each $\alpha$. The latter constraint distinguishes it from the overlap field $\Phi_{\alpha\beta}$ in our model.
}

Numerically, the spin-glass transition is  established in three dimensions \cite{HasenbuschPelissettoVicari2008,BaityJesiEtAl2013,LulliParisiPelissetto2015}, with $\nu=2.562(42)$ and ${\eta=-0.3900(36)}$ \cite{BaityJesiEtAl2013}, and exponents were reported  in four \cite{BanosFernandezMartinMayorYoung2012} and five dimensions \cite{AguilarJanitaMartinMayorMorenoGordoRuizLorenzo2025}.  The authors of the latter note that the three-loop $\epsilon$ expansion converges poorly at ${\epsilon=1}$. The reader may wonder whether the appropriate field theory has been identified, and whether a perturbative RG treatment is sufficient, or whether a more sophisticated  perturbative functional RG  approach is necessary, as is the case for disordered elastic manifolds
\cite{LeDoussalWieseChauve2002,LeDoussalWieseChauve2003,HusemannWiese2017v1,WieseHusemannLeDoussal2018,Wiese2021} and the random-field Ising model \cite{TarjusTissier2008,TissierTarjus2008b,TissierTarjus2012,TissierTarjus2012b}.

Let us now turn to the Nishimori point of the $\pm J$ Ising model.
In two dimensions, the   {Edwards-Anderson} model with a nonzero mean of the couplings has been studied  using
transfer matrices \cite{HoneckerPiccoPujol2001,MerzChalker2002,PiccoHoneckerPujol2006},
Monte Carlo simulations \cite{HasenbuschParisenToldinPelissettoVicari2008,ParisenToldinPelissettoVicari2008},
tensor networks \cite{ChenGuoZhangZhangDeng2024}, and information-theoretic measures \cite{WanDaiZhu2025}.
The location of the Nishimori point was predicted by duality arguments \cite{NishimoriNemoto2002,Ohzeki2008}, and its field theory  reformulated via supersymmetry \cite{GruzbergReadLudwig2001}. 
This multicritical point should not be confused with the weak-disorder fixed point on the paramagnetic--ferromagnetic line, which is described by a replicated $\Phi^4$ theory, the random-bond model.

In three dimensions,   exponents were measured  \cite{HasenbuschParisenToldinPelissettoVicari2007}, and exact values  proposed  \cite{Delfino2024}.
Interest in the {Nishimori} point was renewed by quantum information:
The error threshold of the toric code is a {Nishimori} point \cite{DennisKitaevLandahlPreskill2002,WangHarringtonPreskill2003},
and {Nishimori} criticality arises in states prepared by measurements and shallow circuits \cite{ZhuTantivasadakarnVishwanathTrebstVerresen2022,ChenZhuVerresenSeifBaumerLaydenTantivasadakarnZhuSheldonVishwanathTrebstKandala2023,PutzVasseurLudwigTrebstZhu2025}; see also Ref.~\cite{Nishimori2026}.
These are themselves inference problems, for an Ising model in its paramagnetic phase: in replica language they are described by the theory (\ref{eq:S_initial}) at ${n\to1}$ with a massive field $\Phi_\alpha$, which, by the relation between $n$ and ${n-1}$ replicas \cite{LeDoussalHarris1989,WieseDasNahum2026}, is equivalent to the symmetric theory at ${n\to0}$, i.e.\ to the {Nishimori} point. They have to be distinguished from the measurement of the \emph{critical} Ising model discussed below, where $\Phi_\alpha$ is critical as well.

\begin{table}[t]
\centering
\small
\renewcommand{\arraystretch}{1.25}
\begin{tabular}{>{\raggedright}p{2.3cm} c c >{\raggedright}p{3.9cm} >{\raggedright\arraybackslash}p{5.7cm}}
\toprule
Problem & $n$ & $n_+$ & Perturbative structure & Applications \\
\midrule
Spin-glass transition
& \makecell{${n\to0}$\\ ${\lambda_1=0}$\\[1mm] $\equiv{n\to-1}$\\ ${\lambda_1=\lambda_2}$}
& ${n_+\to0}$
& Expansion in $\epsilon$; ${\eta=-\epsilon/3+  O(\epsilon^2)}$.
\cite{HarrisLubenskyChen1976} ($\epsilon$), \cite{Green1985,YeoMooreAspelmeier2005} ($\epsilon^3$); here to $\epsilon^5$.
& Paramagnet--spin-glass transition of the {Edwards-Anderson} model \cite{EdwardsAnderson1975,HarrisLubenskyChen1976}; numerics in ${d=3}$ \cite{HasenbuschPelissettoVicari2008,BaityJesiEtAl2013}.
\\
\midrule
{Nishimori} point
& \makecell{${n\to0}$\\ ${\lambda_1=\lambda_2}$}
& ${n_+\to1}$
& ${\lambda_*^2\sim\epsilon/(1-n)}$, expansion in $\epsilon$. Equivalent to the theory of $\Phi_{\alpha\beta}$ alone at ${n\to1}$.
\cite{LeDoussalHarris1989} ($\epsilon$), \cite{WieseDasNahum2026} ($\epsilon^2$); here to $\epsilon^5$.
& Multicritical point of the $\pm J$ {Ising} spin glass on the {Nishimori} line \cite{ChenLubensky1977,Nishimori1981,LeDoussalHarris1988,LeDoussalHarris1989}; inference of an {Ising} model in its paramagnetic phase \cite{Iba1999,ZdeborovaKrzakala2016}; error threshold of the toric code with optimal decoding (${d=2}$) \cite{DennisKitaevLandahlPreskill2002,WangHarringtonPreskill2003}; long-range entanglement from measurements and shallow circuits \cite{ZhuTantivasadakarnVishwanathTrebstVerresen2022,ChenZhuVerresenSeifBaumerLaydenTantivasadakarnZhuSheldonVishwanathTrebstKandala2023,PutzVasseurLudwigTrebstZhu2025}.
\\
\midrule
Measurement transition of the critical {Ising} model
& \makecell{${n\to1}$\\ ${\lambda_1=\lambda_2}$}
& ${n_+\to2}$
& One-loop term vanishes; ${\lambda_*^4\sim\epsilon}$, expansion in $\sqrt\epsilon$. Exactly ${\eta=0}$, ${1/\nu_{\rm T}=2}$.
\cite{WieseDasNahum2026}; here to $\epsilon^2$ ($\epsilon^{5/2}$ for $\omega_1$).
& Bayesian inference from measurements of the bond energies of the critical {Ising} model \cite{NahumJacobsen2025,PutzGarrattNishimoriTrebstZhu2026,WieseDasNahum2026}; partial quench \cite{CammarotaBiroli2012}; strong-to-weak symmetry breaking in mixed quantum states \cite{lee2023quantum,chen2024symmetry,lessa2025strong}.
\\
\bottomrule
\end{tabular}
\caption{The three replica limits of the theory (\ref{eq:S_initial}). In all three cases the theory reduces to that of a single symmetric matrix field with vanishing diagonal and a cubic interaction, with $n_+$ replicas: on the line ${\lambda_1=\lambda_2}$, $\Phi_\alpha$ and $\Phi_{\alpha\beta}$ combine into an ${(n+1)\times(n+1)}$ matrix, so that ${n_+=n+1}$ \cite{LeDoussalHarris1988,LeDoussalHarris1989,WieseDasNahum2026}, while for ${\lambda_1=0}$ the field $\Phi_\alpha$ decouples, and ${n_+=n}$. Hence the spin-glass transition (${n=0}$, ${\lambda_1=0}$) is equivalent to the symmetric theory at ${n=-1}$, and the {Nishimori} point (${n=0}$, ${\lambda_1=\lambda_2}$) to the theory of $\Phi_{\alpha\beta}$ alone at ${n=1}$.}
\label{t:replica-limits}
\end{table}

\paragraph{Measurement transition ($n\to 1$).}
The second main application of the model \eq{eq:S_initial} is to inference in the Ising model: 
Suppose that the bond energies of a critical Ising model are measured, with an error of variance ${ 1/\Gamma}$. Given the measurement outcomes, our knowledge of the spin configuration improves.
As the precision $\Gamma$ increases, a phase transition occurs: For ${\Gamma>\Gamma_{\rm c}}$, the measurements carry information on the relative orientation of arbitrarily distant spins \cite{NahumJacobsen2025,WieseDasNahum2026,PutzGarrattNishimoriTrebstZhu2026}.
For an Ising model at infinite temperature, the same inference problem maps onto the {Nishimori} line discussed above \cite{Iba1999,ZdeborovaKrzakala2016}. For the critical Ising model a new universality class arises.
The conditioned ensemble has further interpretations, e.g.\ as a partial quench in which part of the degrees of freedom is frozen \cite{NahumJacobsen2025,CammarotaBiroli2012}, in terms of strong-to-weak symmetry breaking in mixed quantum states \cite{lee2023quantum,chen2024symmetry,lessa2025strong}, or in the context of error correction \cite{DennisKitaevLandahlPreskill2002,WangHarringtonPreskill2003}.

Averages over measurement outcomes are obtained with replicas in the limit ${n\to1}$ \cite{NahumJacobsen2025}.
In this limit, correlation functions of a single replica reduce to those of the unmeasured Ising model, which is Gaussian for ${d>4}$.
Together with the enlarged symmetry, this implies that the anomalous dimensions of both $\Phi_\alpha$ and $\Phi_{\alpha\beta}$ vanish for $d>4$, and that one of the two correlation-length exponents takes its mean-field value, ${1/\nu_T=2}$ \cite{WieseDasNahum2026}.
The second, ${1/\nu_M}$, is nontrivial.
The case ${n=1}$ is special in another respect: while to 1-loop order the symmetric line is attractive for weak coupling,  the 1-loop $\beta$-function on the symmetric line  vanishes at $n=1$, and the RG flow is to strong coupling for $n>1$.
A fixed point on the symmetric line appears only at two-loop order, with ${\lambda_*^4 \sim \epsilon}$, so that exponents are expansions in $\sqrt{\epsilon}$ \cite{WieseDasNahum2026}.
At this order, Ref.~\cite{WieseDasNahum2026} found ${1/\nu_M = 2-\sqrt{\epsilon}+\ldots}$, and multiscaling of the moments of conditioned correlation functions, given by the dimensions of composite operators.
As the fixed point is stable, the  enlarged symmetry emerges in the infrared even when it is absent microscopically; simulations indicate the same in two dimensions \cite{WieseDasNahum2026}, see also Ref.~\cite{PatilPutzTrebstZhuLudwig2026}.
Improving on these leading-order results requires higher loops.

\paragraph{This work.}
We compute the RG functions of the theory (\ref{eq:S_initial}) to five-loop order, for arbitrary $n$.
Each diagram factorizes into a scalar momentum integral,   known from the renormalization of the scalar $\varphi^3$ theory to 2 \cite{Amit1976}, 3 \cite{AlcantaraBonfimKirkhamMcKane1980,AlcantaraBonfirmKirkhamMcKane1981}, 4 \cite{Gracey2015,Pismensky2015}, 5 loops  \cite{BorinskyGraceyKompanietsSchnetz2021,KompanietsPikelner2021}, and 6 loops \cite{Schnetz2025}, and a tensor contraction over replica indices, which contains the   $n$ dependence.
The latter involves constrained sums over replica indices, which are hard to evaluate. We introduce a symmetrization procedure which replaces them by unconstrained sums, and allows for an automated computation.
For the Nishimori line (${n=0}$) we obtain the fixed point, the anomalous dimension $\eta$, both correlation-length exponents and both correction-to-scaling exponents $\omega$ to order $\epsilon^5$. The previous results were to order $\epsilon$ \cite{LeDoussalHarris1989}, and were only recently extended to order $\epsilon^2$ \cite{WieseDasNahum2026}. The special case of a pure tensor theory ($\lambda_1=0$) was treated  before to 3-loop order \cite{Green1985}, with explicit results given  for $n=0$.
The correct answer was obtained in \cite{YeoMooreAspelmeier2005}, which we verified independently.

For the measurement problem (${n=1}$), we obtain the fixed point, $1/\nu_M$ and the correction-to-scaling exponents as series in $\sqrt{\epsilon}$, up to order $\epsilon^{2}$ ($\epsilon^{5/2}$ for $\omega_1$).
We verify to five loops the consequences of the enlarged symmetry: $\beta_1(\lambda,\lambda)=\beta_2(\lambda,\lambda)$ for all $n$, and, at ${n=1}$, the vanishing of the anomalous dimensions and ${1/\nu_T=2}$.
For the composite operators that determine the multiscaling exponents, we give three-loop results.

The resulting series are not of the Borel type, contrary to the familiar situation for the $O(n)$-model in  $\varphi^4$ theory \cite{KompanietsPanzer2017,KompanietsWiese2019} or Lee-Yang and Potts in $\Phi^3$-theory \cite{BorinskyGraceyKompanietsSchnetz2021,KompanietsPikelner2021}, and standard Borel resummation is not applicable.
This appears to be a general feature of perturbation theory for disordered systems, rather than an accident of our model:
the summability of perturbation expansions in disordered systems was found nonexistent in a toy model \cite{BrayMcCarthyMooreRegerYoung1987},
and in the five-loop $\sqrt{\epsilon}$ expansion for the random-bond Ising model \cite{ShalaevAntonenkoSokolov1997}, where, as here for ${n=1}$, the fixed point is degenerate at one-loop order.
An interesting observation was made by \cite{Green1985}: when adding an additional $O(m)$ index to each field $\Phi$, for $m=3$ they believe the series becomes  Borel-summable. 
We regard these observations as an interesting property of replica field theories, both for ${n\to0}$ and ${n\to1}$, and hope that our series, which are among the longest available for such theories, will motivate a more systematic study of their large-order behavior. 

The paper is organized as follows.
In section \ref{s:model} we introduce the model and the symmetrization procedure.
The diagrammatic technique is explained in section~\ref{s:diagrams}.
Section~\ref{s:RG} contains the RG functions, fixed points and critical exponents for ${n=0}$ and ${n=1}$, and section~\ref{s:composite} the renormalization of composite operators and the multiscaling exponents.
Section \ref{Results and  Resummation} discusses resummation. 
Note that from now on we use $d = 6 - 2\varepsilon$, i.e. $\epsilon = 2\varepsilon$.

\section{Model}
\label{s:model}

We start from \Eq{eq:S_initial}.
We use the five-loop results for scalar \(\Phi^3\) theory obtained using the \(R'\) operation \cite{KompanietsPikelner2021,Vasilev2004}. For each diagram, the contribution factorizes into a scalar momentum integral with its subdivergences subtracted, a symmetry factor, and a tensor contraction over replica indices. This contraction, which we call the structural factor, contains all dependence on the replica number \(n\).  
Crucially, the structural factor of the $\mathcal{R}'$-operation for a given diagram coincides with the structural factor of the diagram itself.

The calculation of structural factors involves summing over replica indices. In this model these sums are subject to constraints such as $\alpha<\beta$ and $\alpha<\beta<\gamma$, which complicate the calculation.
To overcome this difficulty, we introduce a symmetrization procedure that allows us to replace constrained sums with unrestricted sums over replica indices, 
thereby simplifying the computation of structural factors and enabling an efficient automated implementation.

\subsection{Symmetrization of the model}

The initial action of the model is given by \eqref{eq:S_initial}.
The model contains two types of fields  $\Phi = \{ \Phi_{\alpha}, \Phi_{\alpha \beta} \}$. 
The one-index field \(\Phi_\alpha\) represents the ferromagnetic (spin) order parameter. The two-index field \(\Phi_{\alpha\beta}\) represents the Edwards-Anderson overlap between replicas and serves as the spin-glass order parameter \cite{LeDoussalHarris1988, LeDoussalHarris1989, ChenLubensky1977}.
The parameters $r_{1,0}$ and $r_{2,0}$ measure the deviations from the ferromagnetic and spin-glass transition temperatures,
 so that the multicritical point corresponds to $r_{1,0}=r_{2,0}=0$.

While the model (\ref{eq:S_initial}) is renormalizable, the constrained sums over replica indices, $\alpha<\beta$ and $\alpha<\beta<\gamma$, complicate the automation of diagrammatic calculations.
To circumvent this difficulty, we introduce a symmetrization procedure: the field $\Phi_{\alpha\beta}$, initially defined for $\alpha<\beta$ only, is extended to all values of the indices $\alpha$ and $\beta$, and the symmetry condition $\Phi_{\alpha\beta}=\Phi_{\beta\alpha}$ is enforced by means of the functional delta function
$\prod_{\alpha<\beta} \delta\left(\Phi_{\alpha\beta} - \Phi_{\beta\alpha}\right)$.
When averaging an arbitrary functional of the fields, we introduce additional functional integrals over the auxiliary fields $\Phi_{\alpha\beta}$ with $\alpha>\beta$.
For the average of an arbitrary functional $\mathcal{F}[\Phi]$ of the fields, we have
\begin{align}\nn
\langle  \mathcal{F}[\Phi] \rangle  
&
= \int \prod_{\alpha} D\Phi_{\alpha} \int \prod_{\beta < \gamma} D\Phi_{\beta\gamma} \, \mathcal{F}[\Phi] \, e^{-S_{\text{initial}}}
\\&
= 
\int \prod_{\alpha} D\Phi_{\alpha} \int \prod_{\alpha \neq \beta} D\Phi_{\alpha\beta} \prod_{\alpha < \beta} \delta(\Phi_{\alpha\beta} - \Phi_{\beta\alpha}) \, \mathcal{F}[\Phi] \, e^{-\Tilde{S}}.
\label{ff_delta}
\end{align}
In the symmetrized action $\Tilde{S}$, the sums are extended over the full range of independent indices. Consequently, the constrained sums are replaced by
\begin{equation}
\sum_{\alpha<\beta}\;\longrightarrow\;\frac{1}{2}\sum_{\alpha\neq\beta},
\qquad
\sum_{\alpha<\beta<\gamma}\;\longrightarrow\;\frac{1}{6}\sum_{\substack{\alpha\neq\beta\neq\gamma\neq\alpha}}.
\end{equation}
In addition, each field $\Phi_{\alpha\beta}$ is replaced by the symmetrized combination
\begin{equation}
\Phi_{\alpha\beta}\;\longrightarrow\;\frac{1}{2}\left(\Phi_{\alpha\beta}+\Phi_{\beta\alpha}\right).
\end{equation}
These summands are  invariant under permutations of the relevant replica indices.
The unrenormalized action in terms of the symmetrized fields  reads
\begin{eqnarray}
\Tilde{S} &=&\int \frac{1}{2}\sum_{\alpha}
\left[
(\nabla \Phi_\alpha)^2
+r_{1,0}\Phi_\alpha^2
\right]
+
\frac{1}{16}\sum_{\alpha\neq\beta}
\left[
(\nabla (\Phi_{\alpha\beta}+\Phi_{\beta\alpha}))^2
+r_{2,0}(\Phi_{\alpha\beta}+\Phi_{\beta\alpha})^2
\right]
\nn \\
&&
+
\frac{\lambda_{1,0}}{4}
\sum_{\alpha\neq\beta}
\Phi_\alpha\Phi_\beta(\Phi_{\alpha\beta}+\Phi_{\beta\alpha})
+
\frac{\lambda_{2,0}}{48}
\sum_{\substack{\alpha\neq\beta\neq\gamma\neq\alpha}}
(\Phi_{\alpha\beta}+\Phi_{\beta\alpha})(\Phi_{\beta\gamma}+\Phi_{\gamma\beta})(\Phi_{\alpha\gamma}+\Phi_{\gamma\alpha}).
\label{eq:S_1}\qquad 
\end{eqnarray}
Using the integral representation of the delta function ($\delta(\varphi) \sim \int D\varphi' e^{-\varphi' \varphi}$) and introducing the auxiliary set of fields $\{\Phi'_{\alpha\beta}\}_{\alpha<\beta}$ in Eq.~\eqref{ff_delta}, we obtain the final form of the symmetrized action
\begin{equation}
\langle  \mathcal{F}[\Phi] \rangle  =
\int \prod_{\alpha} D\Phi_{\alpha} \int \prod_{\alpha \neq \beta} D\Phi_{\alpha\beta} \int \prod_{\alpha < \beta} D\Phi'_{\alpha\beta} \, \mathcal{F}[\Phi] \, e^{-S} 
, \qquad
    S =
    \Tilde{S}
    +
    \int
    \sum_{\alpha<\beta}
    \Phi'_{\alpha\beta}
    \left(
    \Phi_{\alpha\beta}-\Phi_{\beta\alpha}
    \right).
\label{eq:S2}
\end{equation}
With the additional fields and   symmetrization, it is convenient to rewrite the action in terms of the factors $\textit{v}_{1}$, $\textit{v}_{2}$, and $\textit{l}_{2}$ for vertices and lines,
\begin{eqnarray}
\nn
S&=&
\int \frac{1}{2}\sum\limits_{i}
\left([\nabla\Phi_i]^2
+ r_{1,0}[\Phi_i]^2
\right)
%\\&
+
\frac{1}{8} \sum\limits_{i_1,i_2,i_3,i_4}
\textit{l}_{2(i_1 i_2; i_3i_4)}
\left(
\nabla\Phi_{i_1i_2}
\nabla\Phi_{i_3i_4}
+
r_{2,0}
\Phi_{i_1i_2}
\Phi_{i_3i_4}
\right)
\\ 
\nn
& &
+
\frac{\lambda_{1,0}}{2} \sum\limits_{i_1,i_2,i_3,i_4}
\textit{v}_{1(i_1; i_2; i_3i_4)}
\Phi_{i_1}
\Phi_{i_2}
\Phi_{i_3i_4}
\\&&
+
\frac{\lambda_{2,0}}{3!} \sum\limits_{i_1,i_2,i_3,i_4,i_5,i_6}
\textit{v}_{2(i_1i_2; i_3i_4; i_5i_6)}
\Phi_{i_1i_2}
\Phi_{i_3i_4}
\Phi_{i_5i_6}
%\\&
+
\sum_{\alpha<\beta}
\Phi_{\alpha\beta}^{\prime}
\left(
\Phi_{\alpha\beta}
-
\Phi_{\beta\alpha}
\right).
\label{eq:S2fact}
\end{eqnarray}
In the symmetrized index notation, the vertex factors are variational derivatives of the corresponding interaction terms,
\begin{align}\label{eq:variational}
    &\textit{v}_{1(i_1; i_2; i_3i_4)} = \frac{\delta^3 V_1}{\delta \Phi_{i_1}\delta\Phi_{i_2}\delta\Phi_{i_3i_4}},
    \quad V_1 \equiv \frac{1}{4} \sum_{\alpha\neq\beta}
    \Phi_\alpha\Phi_\beta(\Phi_{\alpha\beta}+\Phi_{\beta\alpha}),
\\
    &\textit{v}_{2(i_1i_2; i_3i_4; i_5i_6)} = \frac{\delta^3 V_2}{\delta \Phi_{i_1i_2}\delta\Phi_{i_3i_4}\delta\Phi_{i_5i_6}},
    \quad 
    V_2 \equiv \frac{1}{48}
    \sum_{\substack{\alpha\neq\beta\neq\gamma\neq\alpha}}
(\Phi_{\alpha\beta}+\Phi_{\beta\alpha})(\Phi_{\beta\gamma}+\Phi_{\gamma\beta})(\Phi_{\alpha\gamma}+\Phi_{\gamma\alpha}),
\end{align}
where $V_1$ and $V_2$ are the interaction terms from \Eq{eq:S_1}.
By eliminating the restrictions on the summation indices, the vertices can be rewritten as
\begin{align}
    &V_1 = \frac{1}{4} \sum_{\alpha, \beta}
    \Phi_\alpha\Phi_\beta(\Phi_{\alpha\beta}+\Phi_{\beta\alpha}) - \frac{1}{2} \sum_{\alpha}
    \Phi_\alpha\Phi_\alpha \Phi_{\alpha\alpha},
\\
    &V_2 = \frac{1}{48}\sum_{\substack{\alpha,\beta,\gamma}}
(\Phi_{\alpha\beta}+\Phi_{\beta\alpha})(\Phi_{\beta\gamma}+\Phi_{\gamma\beta})(\Phi_{\alpha\gamma}+\Phi_{\gamma\alpha}) - 
\frac{1}{8}\sum_{\substack{\alpha,\beta}}
\Phi_{\alpha\alpha}(\Phi_{\alpha\beta}+\Phi_{\beta\alpha})^2
+ \frac{1}{3}\sum_{\substack{\alpha}}\Phi_{\alpha\alpha}^3\;.
\label{eq:variational2}
\end{align}
From Eqs.~(\ref{eq:variational})-(\ref{eq:variational2}), it follows that the factors take the form
\begin{equation}
    \textit{v}_{1(i_1; i_2; i_3i_4)}
    =
    \frac{1}{2}
    \left[
    \delta_{i_1i_3}\delta_{i_2i_4}
    +
    \delta_{i_1i_4}\delta_{i_2i_3}
    -
    2\delta^{(4)}_{i_1i_2i_3i_4}
    \right],
\label{eq:vf2}
\end{equation}

\begin{align}
\textit{v}_{2(i_1i_2;i_3i_4;i_5i_6)}
={}&\frac{1}{8}\Big(
    \delta_{i_1i_6}\delta_{i_2i_4}\delta_{i_3i_5}
   +\delta_{i_1i_4}\delta_{i_2i_6}\delta_{i_3i_5}
   +\delta_{i_1i_5}\delta_{i_2i_4}\delta_{i_3i_6}
   +\delta_{i_1i_4}\delta_{i_2i_5}\delta_{i_3i_6}
\nonumber\\
&\qquad
   +\delta_{i_1i_6}\delta_{i_2i_3}\delta_{i_4i_5}
   +\delta_{i_1i_3}\delta_{i_2i_6}\delta_{i_4i_5}
   +\delta_{i_1i_5}\delta_{i_2i_3}\delta_{i_4i_6}
   +\delta_{i_1i_3}\delta_{i_2i_5}\delta_{i_4i_6}
\nonumber\\
&\qquad
   -2\delta_{i_4i_6}\delta^{(4)}_{i_1i_2i_3i_5}
   -2\delta_{i_4i_5}\delta^{(4)}_{i_1i_2i_3i_6}
   -2\delta_{i_3i_6}\delta^{(4)}_{i_1i_2i_4i_5}
   -2\delta_{i_3i_5}\delta^{(4)}_{i_1i_2i_4i_6}
\nonumber\\
&\qquad
   -2\delta_{i_2i_6}\delta^{(4)}_{i_1i_3i_4i_5}
   -2\delta_{i_2i_5}\delta^{(4)}_{i_1i_3i_4i_6}
   -2\delta_{i_2i_4}\delta^{(4)}_{i_1i_3i_5i_6}
   -2\delta_{i_2i_3}\delta^{(4)}_{i_1i_4i_5i_6}
\nonumber\\
&\qquad
   -2\delta_{i_1i_6}\delta^{(4)}_{i_2i_3i_4i_5}
   -2\delta_{i_1i_5}\delta^{(4)}_{i_2i_3i_4i_6}
   -2\delta_{i_1i_4}\delta^{(4)}_{i_2i_3i_5i_6}
   -2\delta_{i_1i_3}\delta^{(4)}_{i_2i_4i_5i_6}
\nonumber\\
&\qquad
   +16\delta^{(6)}_{i_1i_2i_3i_4i_5i_6}
\Big).
\label{eq:vf3}
\end{align}
To enforce the summation conditions when switching from summation over ordered indices to summation over all indices, we introduce the generalized delta symbols (see e.g. \cite{AdzhemyanIvanovaKompanietsKudlisSokolov2019}):
\begin{equation}
    \delta^{(4)}_{i_1i_2i_3i_4}
    =
    \begin{cases}
        1,  & i_1=i_2=i_3=i_4 \\
        0, & \mbox{otherwise}
        \end{cases},
    \qquad \qquad
     \delta^{(6)}_{i_1 i_2 i_3 i_4 i_5 i_6} =\begin{cases}
        1,  & i_1=i_2=i_3=i_4=i_5=i_6 \\
        0, & \mbox{otherwise}
        \end{cases}
\end{equation}
Applying a similar treatment to the summation in the quadratic part of the action yields the line factor. Due to the identical index structure, it is related to the vertex factor by
\begin{equation}
    \textit{l}_{2(i_1 i_2; i_3i_4)} = 2\textit{v}_{1(i_1; i_2; i_3i_4)}.
\end{equation}
In the resulting action, all constrained sums have been replaced by unconstrained sums over the full range of indices, and an additional term containing the auxiliary fields $\Phi'_{\alpha\beta}$  has emerged. This model  remains renormalisable. The connection between the renormalization of the symmetrized and original theories is established in the following section.

\subsection{Renormalization of the model}

The introduction of the auxiliary fields $\Phi'_{\alpha\beta}$ and the associated constraint does not modify the original theory. Upon integration over the auxiliary fields, the original delta function is recovered:
\begin{equation}
    \int \mathcal{D}\Phi'\,
    \exp\left[
    -\sum_{\alpha<\beta}
    \Phi'_{\alpha\beta}
    \left(
    \Phi_{\alpha\beta}
    -
    \Phi_{\beta\alpha}
    \right)
    \right]
    \sim
    \prod_{\alpha<\beta}
    \delta\left(
    \Phi_{\alpha\beta}
    -
    \Phi_{\beta\alpha}
    \right),
\label{eq:delta_recovery}
\end{equation}
which implies that the symmetrized theory is equivalent to the original one.
Consequently, the symmetrized action can be employed to compute the ultraviolet divergences of the original theory.
We work at the multicritical point, \(r_{1,0}=r_{2,0}=0\), in \(d=6-2\varepsilon\) dimensions. The mass parameters are subsequently introduced as sources coupled to quadratic composite operators. The renormalized massless action reads
\begin{align}
S^R
={}&\int 
\frac{1}{2}
Z_1\sum\limits_i
[\nabla\Phi_i^R]^2
+
\frac{1}{8}
Z_3\sum\limits_{i_1,i_2,i_3,i_4}
\textit{l}_{2(i_1 i_2;i_3i_4)}
\nabla\Phi_{i_1i_2}^R
\nabla\Phi_{i_3i_4}^R
\nn
\\
&+
Z_5\frac{\lambda_1\mu^\varepsilon}{2}
\sum\limits_{i_1,i_2,i_3,i_4}
\textit{v}_{1(i_1;i_2;i_3i_4)}
\Phi_{i_1}^R
\Phi_{i_2}^R
\Phi_{i_3i_4}^R
+
Z_6\frac{\lambda_2\mu^\varepsilon}{3!}
\sum\limits_{i_1,i_2,i_3,i_4,i_5,i_6}
\textit{v}_{2(i_1 i_2;i_3 i_4;i_5 i_6)}
\Phi_{i_1i_2}^R
\Phi_{i_3i_4}^R
\Phi_{i_5i_6}^R
\nn
\\
&+
Z_7
\sum_{\alpha<\beta}
\Phi_{\alpha\beta}^{\prime R}
\left(
\Phi_{\alpha\beta}^R
-
\Phi_{\beta\alpha}^R
\right).
\label{eq:S2R}
\end{align}
The renormalization constants $Z_i$ are associated to the renormalization constants of the fields and parameters by
\begin{equation}
    Z_1=Z^2_{\Phi_i},
\qquad
    Z_3=Z^2_{\Phi_{ij}},
\qquad
    Z_5=Z_{\lambda_1}Z^2_{\Phi_i} Z_{\Phi_{ij}},
\qquad
    Z_6=Z_{\lambda_2}Z^3_{\Phi_{ij}}.
\label{eq:Z56}
\end{equation}
Renormalized fields and parameters are expressed in terms of bare ones as
\begin{equation}
    \Phi_{i}
    =
    Z_{\Phi_i}\Phi_i^R,
\qquad
    \Phi_{i j}
    =
    Z_{\Phi_{ij}}\Phi_{ij}^R,
\qquad
    \lambda_{1,0}
    =
    \mu^{\varepsilon}
    Z_{\lambda_1}\lambda_1,
\qquad
    \lambda_{2,0}
    =
    \mu^{\varepsilon}
    Z_{\lambda_2}\lambda_2.
\label{eq:param_ren}
\end{equation}
The auxiliary fields \(\Phi'_{\alpha\beta}\) enter the action only through the bilinear constraint,
  and do not appear in any interaction vertex. This term therefore receives no loop corrections, and we set 
\begin{equation}
    Z_7 = 1.
\end{equation}
The renormalization constants were computed using the $K\mathcal{R}'$-operation \cite{Vasilev2004}, where $\mathcal{R}'$ subtracts subgraph counterterms and $K$ extracts the divergent part.
Each of the renormalization constants $Z_1$, $Z_3$, $Z_5$, and $Z_6$ is given by
\begin{equation}
    Z = 1 + \sum\limits_{\gamma} c_{T_2(\gamma)} s_{\gamma}(n) (-\lambda_1) ^{n_1} (-\lambda_2) ^{n_2} \mathcal{KR}'[T_1(\gamma)],
\label{eq:Z_KR1}
\end{equation}
where the sum runs over all diagrams $\gamma$ of the corresponding 1PI Green function.
In this expression, $\mathcal{KR}'[T_1(\gamma)]$ is understood as the $\mathcal{KR}'$-operation acting on the index-free diagram $T_1(\gamma)$ in the scalar $\varphi^3$ theory with $\Phi_{\alpha}$ and $\Phi_{\alpha\beta}$ replaced by $\varphi$. Here $c_{T_2(\gamma)}$ is the symmetry factor of $T_2(\gamma)$ in the two-component model, where the fields $\Phi_\alpha$ and $\Phi_{\alpha\beta}$ are considered scalar; $s_{\gamma}(n)$ is the structural factor of $\gamma$.
The  exponents $n_1$ and $n_2$ are given by
\begin{equation}
\label{eq:n1n2}
    (n_1,n_2)=
    \begin{cases}
        (N_1,N_2),   & \text{for } Z_1, Z_3 \text{ and } Q_{ik},\\
        (N_1-1,N_2), & \text{for } Z_5,\\
        (N_1,N_2-1), & \text{for } Z_6,
    \end{cases}
\end{equation}
where $N_1$ and $N_2$ are the numbers of vertices
of the first and second types, respectively, in the
diagram $\gamma$. The subtraction of unity in the last two cases accounts for the coupling constant factored out of the corresponding tree-level vertex.
A detailed explanation is given in the following section.

The temperature parameters $r_1$ and $r_2$ can be regarded as    quantities proportional to the sources coupled to the composite operators \cite{Vasilev2004}. We consider the   quadratic operators
\begin{equation}
    F_1 \left( \Phi \right) =  \sum\limits_{i}
\Phi_i^2,
\qquad F_2 \left( \Phi \right) = \sum\limits_{i_1,i_2,i_3,i_4}
\textit{l}_{2(i_1 i_2; i_3i_4)}
\Phi_{i_1i_2}
\Phi_{i_3i_4}. 
\end{equation}
Since these operators have the same canonical dimension, they mix under renormalization \cite{Vasilev2004}. The mixing matrix $Q$ is defined by
\begin{equation}
    [F_i(\Phi)]_R = Q_{ik} F_k(\Phi).
\label{eq:mixing_matrix}
\end{equation}
Its matrix elements are obtained via the $\mathcal{KR}'$-operation as
\begin{equation}
    Q_{ik} = \delta_{ik} - \sum\limits_{\gamma_{ik}} c_{T_2(\gamma_{ik})} s_{\gamma_{ik}}(n) (-\lambda_1) ^{n_{1}} (-\lambda_2) ^{n_{2}} \mathcal{KR}'[T_1(\gamma_{ik})],
\label{eq:Q_KR1}
\end{equation}
where $\gamma_{ik}$ are the diagrams with an insertion of $F_i$ that contribute to the renormalization of $F_k$; the symbols $T_1$, $T_2$,  $c_\gamma$, $n_{1}$, and $n_{2}$ have the same meaning as above \eqref{eq:Z_KR1},\eqref{eq:n1n2}.
The renormalization matrix of the sources is  
\begin{equation}
    Z^a_{ik} = Q_{ik} (Z_{\Phi_{\alpha}})^{-n_{k1}}(Z_{\Phi_{\alpha\beta}})^{- n_{k2}},
\label{eq:source_renormalization}
\end{equation}
where $n_{k1}$ and $n_{k2}$ are the numbers of fields $\Phi_{\alpha}$ and $\Phi_{\alpha\beta}$  in the operator $F_k$.

\section{Diagrammatic technique}
\label{s:diagrams}
The field $\Phi'$ enters only into the quadratic part of the action, and does not appear in the interaction terms. Consequently, it does not participate in the construction of the diagrams necessary for the renormalization of the model. For this reason, the mixed $\Phi \Phi'$ propagator is omitted.
The propagators corresponding to the model (\ref{eq:S2fact}) can be written  in momentum space as  
\begin{equation}
\langle  \Phi_{i_1} \Phi_{i_2} \rangle  = \frac{\delta_{i_1i_2}}{k^2} = 
\begin{tikzpicture}[baseline=(v1), node distance=1.6cm]
\coordinate (v1); 
\coordinate[right=of v1] (v2);
\draw (v1) -- (v2) node[midway, sloped, above] {\tiny $1 \quad \qquad 2$};
\end{tikzpicture}~,
\label{prop_psipsi1}
\end{equation}
\begin{equation}
    \hspace{1.1cm} \langle  \Phi_{i_1 i_2} \Phi_{i_3i_4} \rangle  = \frac{\textit{l}_{2(i_1 i_2; i_3i_4)}}{k^2} = 
    \begin{tikzpicture}[baseline=(v1), node distance=1.6cm]
    \coordinate (v1); 
    \coordinate[right=of v1] (v2);
    \draw[double, double distance=1.3pt] (v1) -- (v2) node[midway, sloped, above] {\tiny $1,2 \qquad 3,4$};
    \end{tikzpicture}~.
\label{prop_psipsi2}
\end{equation}
The notation in Eqs.~(\ref{prop_psipsi1}, \ref{prop_psipsi2}) implies that $\langle  \Phi_{\alpha} \Phi_{\alpha} \rangle  = \langle  \Phi_{\alpha \beta} \Phi_{\alpha \beta} \rangle  = \langle  \Phi_{\alpha \beta} \Phi_{\beta \alpha} \rangle  = \frac{1}{k^2}$ for $\alpha \neq \beta$, and vanishes otherwise. The use of $\delta_{i_1 i_2}$ and $\textit{l}_{2(i_1,i_2;i_3,i_4)}$ is convenient for the subsequent calculation of structural factors.
The interaction vertices    are
\begin{equation}
    \vcenter{\hbox{\begin{tikzpicture}
[node distance=1.3cm, double distance=1.3pt]
    \coordinate[vertex] (v1) at (0, 0);
    \coordinate[right=of v1] (x1);
    \coordinate[above=of v1] (y1);
    \coordinate (e1) at ($(v1) - (v1)!0.8!(x1) - (v1)!0.6!(y1)$);
    \coordinate (e2) at ($(v1) + (v1)!0.7!(y1)$);
    \coordinate (e3) at ($(v1) + (v1)!0.8!(x1) - (v1)!0.6!(y1)$);

    \draw (v1) -- (e1) node[midway, sloped, above] {\tiny $1$};
    \draw[double] (v1) -- (e2) node[midway, sloped, above] {\tiny $3,4$};
    \draw (v1) -- (e3) node[midway, sloped, above] {\tiny $2$};
\end{tikzpicture}}} \sim \lambda_{1,0} \cdot \textit{v}_{1(i_1;i_2;i_3i_4)}~, \qquad \qquad \vcenter{\hbox{\begin{tikzpicture}
[node distance=1.3cm, double distance=1.3pt]
    \coordinate[vertex] (v1) at (0, 0);
    \coordinate[right=of v1] (x1);
    \coordinate[above=of v1] (y1);
    \coordinate (e1) at ($(v1) - (v1)!0.8!(x1) - (v1)!0.6!(y1)$);
    \coordinate (e2) at ($(v1) + (v1)!0.7!(y1)$);
    \coordinate (e3) at ($(v1) + (v1)!0.8!(x1) - (v1)!0.6!(y1)$);

    \draw[double] (v1) -- (e1) node[midway, sloped, above] {\tiny $1,2$};
    \draw[double] (v1) -- (e2) node[midway, sloped, above] {\tiny $3,4$};
    \draw[double] (v1) -- (e3) node[midway, sloped, above] {\tiny $5,6$};
\end{tikzpicture}}} \sim \lambda_{2,0} \cdot \textit{v}_{2(i_1i_2;i_3i_4;i_5i_6)}~.
\end{equation}
Each vertex carries the corresponding tensor factor $v_1$ or $v_2$ which encodes the index structure of the interaction.
Each diagram is given by the product of all vertices and propagators. As an illustration, consider the two-loop diagram
\begin{equation}
    \gamma(i_1; i_2; i_3, i_4) = 
    \vcenter{\hbox{\begin{tikzpicture}[node distance=1.3cm, double distance=1.3pt, font=\fontsize{2}{3}\selectfont]
    \coordinate[vertex] (v1) at (0, 0);
    \coordinate[right=of v1] (x1);
    \coordinate[above=of v1] (y1);
    \coordinate[vertex] (v2) at ($(v1)!1.5!(x1) + (v1)!2.6!(y1)$);%(1.5, 2.6);
    \coordinate[vertex] (v3) at ($(v1)!3.0!(x1)$);%(3, 0);
    \coordinate[vertex] (v4) at ($(v1)!0.5!(v2)$);
    \coordinate[vertex] (v5) at ($(v2)!0.5!(v3)$);
    \coordinate (e1) at ($(v1) - (v1)!0.8!(x1) - (v1)!0.6!(y1)$);%(-0.8, -0.6)$);
    \coordinate (e2) at ($(v2) + (v1)!0.7!(y1)$);%(0, 0.7)$);
    \coordinate (e3) at ($(v3) + (v1)!0.8!(x1) - (v1)!0.6!(y1)$);%(0.8, -0.6)$);

    \draw (v1) -- (v4) node[midway, sloped, above] {$5 \quad \qquad \qquad 15$} node[midway, sloped, below] {\textcolor{blue}{$p_1 + k$}};
    \draw[double] (v4) -- (v2) node[midway, sloped, above] {$17,18 \qquad 11,12$} node[midway, sloped, below] {\textcolor{blue}{$p_1 + q$}};
    \draw[double] (v2) -- (v5) node[midway, sloped, above] {$13,14 \qquad 21,22$} node[midway, sloped, below] {\textcolor{blue}{$p_2 + q$}};
    \draw (v5) -- (v3) node[midway, sloped, above] {$20 \quad \qquad \qquad 8$} node[midway, sloped, below] {\textcolor{blue}{$p_2 + k$}};
    \draw (v4) -- (v5) node[midway, above] {$16 \qquad \qquad 19$} node[midway, sloped, below] {\textcolor{blue}{$k -  q$}};
    \draw[double] (v1) -- (v3) node[midway, below] {$6,7 \qquad \qquad \qquad \qquad \qquad 9,10$} node[midway, sloped, below] {\textcolor{blue}{$k$}};

    \draw (v1) -- (e1) node[midway, sloped, above] {$\qquad \quad 1$} node[midway, sloped, below] {\textcolor{blue}{$p_1$}};
    \draw[double] (v2) -- (e2) node[midway, sloped, above] {$3,4 \quad$} node[midway, sloped, below] {\textcolor{blue}{$p_1 - p_2$}};
    \draw (v3) -- (e3) node[midway, sloped, above] {$2 \qquad \quad$} node[midway, sloped, below] {\textcolor{blue}{$p_2$}};

    \foreach \p in {v1, v2, v3, v4, v5} \fill (\p) circle (0.5pt);
\end{tikzpicture}}} ~~.
\end{equation}
The integrand of the diagram is
\begin{align}
    \nn
    \gamma(i_1; i_2; i_3, i_4) {}& \sim \sum_{i_n, n\ge 5} \frac{\delta_{i_5 i_{15}}}{(p_1+k)^2} \cdot \frac{\delta_{i_{16} i_{19}}}{(k-q)^2} 
    \cdot \frac{\delta_{i_8 i_{20}}}{(p_2+k)^2} \cdot \frac{\textit{l}_{2(i_6 i_7; i_9 i_{10})}}{k^2} \cdot \frac{\textit{l}_{2(i_{11} i_{12};i_{17} i_{18})}}{(p_1+q)^2} \cdot \frac{\textit{l}_{2(i_{13} i_{14}; i_{21} i_{22})}}{(p_2+q)^2} 
    \\ &
    \cdot
    \textit{v}_{1(i_1;i_5;i_6 i_7)} 
    \cdot \textit{v}_{1(i_2;i_8;i_9 i_{10})} \cdot \textit{v}_{1(i_{15};i_{16};i_{17} i_{18})} \cdot \textit{v}_{1(i_{19};i_{20};i_{21} i_{22})} \cdot \textit{v}_{2(i_3 i_4;i_{11} i_{12};i_{13} i_{14})} .
\end{align}
Let us consider the index-free (scalar) diagram $T_1(\gamma(i_1; i_2; i_3, i_4))=T_1(\gamma)$:
\begin{equation}
    T_1(\gamma) = 
    \vcenter{\hbox{\begin{tikzpicture}[node distance=1.3cm, double distance=1.3pt, font=\fontsize{2}{3}\selectfont]
    \coordinate[vertex] (v1) at (0, 0);
    \coordinate[right=of v1] (x1);
    \coordinate[above=of v1] (y1);
    \coordinate[vertex] (v2) at ($(v1)!1.5!(x1) + (v1)!2.6!(y1)$);%(1.5, 2.6);
    \coordinate[vertex] (v3) at ($(v1)!3.0!(x1)$);%(3, 0);
    \coordinate[vertex] (v4) at ($(v1)!0.5!(v2)$);
    \coordinate[vertex] (v5) at ($(v2)!0.5!(v3)$);
    \coordinate (e1) at ($(v1) - (v1)!0.8!(x1) - (v1)!0.6!(y1)$);%(-0.8, -0.6)$);
    \coordinate (e2) at ($(v2) + (v1)!0.7!(y1)$);%(0, 0.7)$);
    \coordinate (e3) at ($(v3) + (v1)!0.8!(x1) - (v1)!0.6!(y1)$);%(0.8, -0.6)$);

    \draw (v1) -- (v4)  node[midway, sloped, above] {\textcolor{blue}{$p_1 + k$}};
    \draw (v4) -- (v2) node[midway, sloped, above] {\textcolor{blue}{$p_1 + q$}};
    \draw (v2) -- (v5) node[midway, sloped, above] {\textcolor{blue}{$p_2 + q$}};
    \draw (v5) -- (v3) node[midway, sloped, above] {\textcolor{blue}{$p_2 + k$}};
    \draw (v4) -- (v5) node[midway, sloped, below] {\textcolor{blue}{$k -  q$}};
    \draw (v1) -- (v3) node[midway, sloped, below] {\textcolor{blue}{$k$}};

    \draw (v1) -- (e1)  node[midway, sloped, below] {\textcolor{blue}{$p_1$}};
    \draw (v2) -- (e2) node[midway, sloped, below] {\textcolor{blue}{$p_1 - p_2$}};
    \draw (v3) -- (e3)  node[midway, sloped, below] {\textcolor{blue}{$p_2$}};

    \foreach \p in {v1, v2, v3, v4, v5} \fill (\p) circle (0.5pt);
\end{tikzpicture}}}
    \sim \frac{1}{(p_1+k)^2 (k-q)^2 (p_2+k)^2 k^2 (p_1+q)^2 (p_2+q)^2}.
\end{equation} 
It can be shown that 
\begin{equation}
\gamma(i_1; i_2; i_3, i_4) = s_\gamma(n) \cdot \textit{v}_{1(i_1; i_2; i_3 i_4)} \cdot T_1(\gamma).
\label{eq:diagrams_relation}
\end{equation}
The structural factor is 
\begin{align}
    \nn
    s_\gamma(n) & \cdot \textit{v}_{1(i_1; i_2; i_3 i_4)} = \sum_{i_n, n\geq 5}\delta_{i_5 i_{15}} \cdot \delta_{i_{16}  i_{19}} \cdot \delta_{i_8 i_{20}} \cdot \textit{l}_{2(i_6 i_7; i_9 i_{10})} \cdot \textit{l}_{2(i_{11} i_{12}; i_{17} i_{18})} \cdot l_{2(i_{13} i_{14}; i_{21} i_{22})}
    \\
    & \qquad \cdot \textit{v}_{1(i_1; i_5; i_6 i_7)} 
    \cdot \textit{v}_{1(i_2; i_8; i_9 i_{10})} \cdot \textit{v}_{1(i_{15}; i_{16}; i_{17} i_{18})} \cdot \textit{v}_{1(i_{19}; i_{20}; i_{21} i_{22})} \cdot \textit{v}_{2(i_3 i_4; i_{11} i_{12}; i_{13} i_{14})}.
\end{align}
It is
\begin{equation}
    s_{\gamma}(n) = n-2.
\end{equation}
 For the sake of completeness, let us give the value of the symmetry factor for this diagram, $c_{T_2(\gamma)} = 1$.
The same relation as in Eq.~(\ref{eq:diagrams_relation}) holds for the $\mathcal{R}'$-operations of the diagrams, since the counterterms have the same index structure \cite{Vasilev2004}.
Moreover, since the propagators coincide with those of the scalar $\varphi^3$ model, the results for the $\mathcal{KR}'$-operations of scalar diagrams from \cite{KompanietsPikelner2021} are directly applicable here.
Thus,  calculating the $\mathcal{KR}'$-operations for the diagrams of the tensor model reduces to computing the structural factors $s_{\gamma}(n)$ for the entire set of diagrams $\gamma$ arising in the tensor model (\ref{eq:S2R}). As a consequence, the renormalization constants in Eqs.~(\ref{eq:Z_KR1}) and (\ref{eq:Q_KR1}) 
involve the symmetry factors \(c_{T_2(\gamma)}\) and   structural factors \(s_\gamma(n)\).

\section{Renormalization group}
\label{s:RG}

All calculations are performed in  $d = 6 - 2\varepsilon$. In the minimal subtraction scheme, the renormalization constants have the form of an expansion in negative powers of $\varepsilon$,
\begin{equation}
    Z_i(\lambda_1,\lambda_2,\varepsilon)
    =
    1+
    \sum_{k=1}^{\infty}
    \frac{Z_i^{(k)}(\lambda_1,\lambda_2)}
    {\varepsilon^k}.
\label{eq:Z_expansion}
\end{equation}
Due to the relations between higher-order and lower-order poles, the anomalous dimensions can be computed using only the simple pole,
\begin{equation}
    \gamma_i(\lambda_1,\lambda_2)
= \left(\beta_1(\lambda_1,\lambda_2)\partial_{\lambda_1} +\beta_2(\lambda_1,\lambda_2)\partial_{\lambda_2} \right) \ln Z_i = - (\lambda_1\partial_{\lambda_1} + \lambda_2\partial_{\lambda_2}) Z_i^{(1)} .
\label{eq:anomalous_dimensions_det}
\end{equation}
The $\beta$-functions are given by\footnote{We use the UV-flow \cite{Vasilev2004}, while in \cite{WieseDasNahum2026} the IR flow was used, resulting in the opposite global sign for the beta function.}
\begin{equation}
    \beta_{\lambda_i}(\lambda_1, \lambda_2) = -\lambda_i (\varepsilon + \gamma_{\lambda_i}), \qquad i=1,2.
\label{eq:beta1_recursive}
\end{equation}
The anomalous dimensions of the sources for the composite operators ($\gamma_{r_1}, \, \gamma_{r_2}$) can be found as the eigenvalues of the matrix of anomalous dimensions ($\gamma^a$) using the renormalization matrix $Z^a$ from Eq.~(\ref{eq:source_renormalization}):
\begin{equation}
\label{eq:anomalous_dimensions_composite}
    \gamma^a =   - (\lambda_1\partial_{\lambda_1} + \lambda_2\partial_{\lambda_2}) Z^{a(1)} .
\end{equation}
The fixed point $(\lambda_1^*,\lambda_2^*)$ is defined by
\begin{equation}
    \beta_1(\lambda_1^*,\lambda_2^*)=0,
    \qquad
    \beta_2(\lambda_1^*,\lambda_2^*)=0.
\label{eq:fixed_point}
\end{equation}
Its stability is determined by the matrix
\begin{equation}
    \omega_{ij}
    =
    \frac{\partial\beta_i}
    {\partial\lambda_j}
    \bigg|_{\lambda=\lambda^*},
    \qquad
    i,j=1,2.
\label{eq:stability_matrix}
\end{equation}
The fixed point is stable in the infrared region if the real parts of both eigenvalues of the matrix $\Omega$ are positive.
The $\beta$-functions $\beta_1(\lambda_1, \lambda_2)$ and $\beta_2(\lambda_1, \lambda_2)$ possess the property that $\beta_1 (\lambda, \lambda) = \beta_2 (\lambda,\lambda)$, for any $n$ \cite{WieseDasNahum2026}. We have confirmed this property at five-loop order. Consequently, among the fixed points at arbitrary $n$, there exist solutions with equal couplings that can be determined from either of the $\beta$-functions. As we will see below, these are precisely the stable fixed points at $n=0$ and $n=1$.
Throughout the remainder of this paper, the results are given in the normalization $\frac{\lambda_i^2}{64 \pi^3} \to \lambda_i^2$ for both $i=1,2$.

\begin{figure}[t]
\fig{1.0}{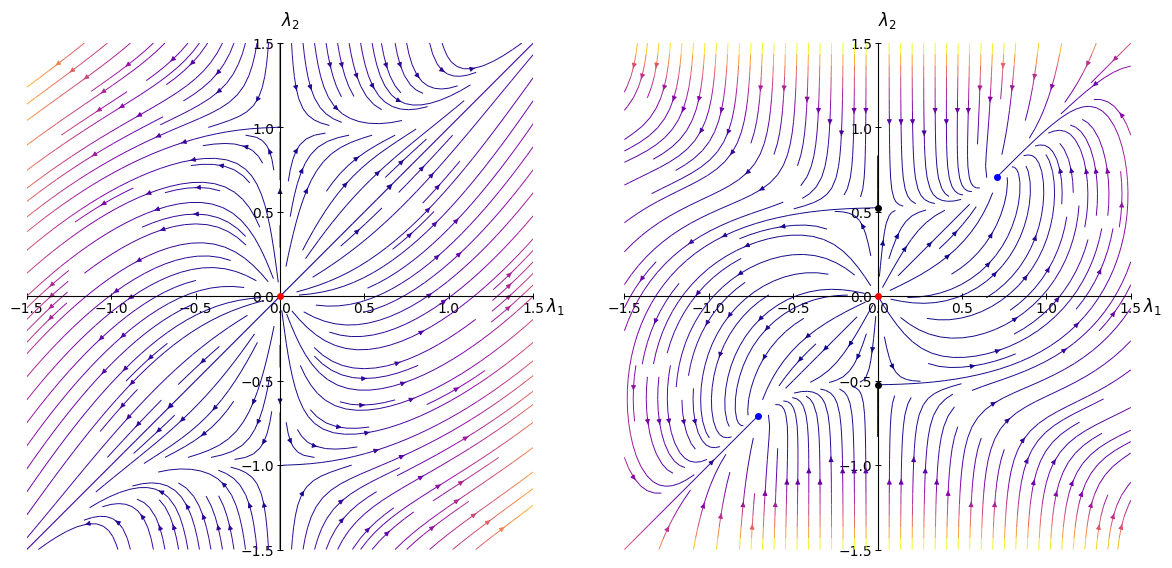}
\caption{Left: Flow diagram at 1-loop order for $n=1$, $\varepsilon=1/2$. Right: the same at 2-loop order;  a non-trivial fixed point has appeared at $\lambda_1 = \lambda_2 = \lambda^*$, see \Eq{lambda*}.}
\end{figure}

\subsection{IR-stable fixed point}
An analysis of the infrared-stable fixed points reveals that, in both physically relevant cases, $n=0$ and $n=1$, the stable fixed point is the symmetric one with $\lambda_1^* = \lambda_2^*$.
Since the full expressions for the $\beta$-functions are rather lengthy, we present here only the $\beta$-functions for $n=0$ and $n=1$ on the symmetric line $\lambda_1 = \lambda_2$.
The complete results for arbitrary $n$ are given in the supplementary material.
In the spin-glass limit, \(n\to0\), the $\beta$-functions take the form
\begin{align}
\beta_1(\lambda, \lambda) &= \beta_2(\lambda, \lambda) \nn\\
\nn
&= -\varepsilon\lambda + \frac{1}{2}\lambda^3 + \frac{175}{36}\lambda^5
+ \left(\frac{71167}{2592} + \frac{99}{2}\zeta_3\right)\lambda^7 \\
\nn
&+ \frac{1}{46656}\left(-32615897 - 44197920\zeta_3 + 1154736\zeta_4 + 23483520\zeta_5\right)\lambda^9 \\
\nn
&+ \frac{1}{1679616}\Big(2239040647 + 52654510404\zeta_3 - 22479140736\zeta_3^2 - 692929080\zeta_4 \\
&\qquad\qquad - 223784207352\zeta_5 + 792568800\zeta_6 + 195106713984\zeta_7\Big)\lambda^{11} + O(\lambda^{13}).
\label{eq:beta_series}
\end{align}
The symmetric infrared-stable fixed point where the $\beta$-functions  (\ref{eq:fixed_point}) vanish at five loops is
\begin{align}
    \nn
    \lambda_1^{*2} = \lambda_2^{*2}
    ={}& 2\varepsilon
    -\frac{350}{9}\varepsilon^2
    +\left(
    \frac{173833}{162}
    -792\zeta_3
    \right)\varepsilon^3
    \\
    \nn
    &
    +
    \frac{1}{729}
    \left(
    78231960\zeta_3
    -577368\zeta_4
    -11741760\zeta_5
    -6150239
    \right)\varepsilon^4
    \\ \nn
    &+
    \frac{1}{5832}
    \left(
    10482670080\zeta_3^2
    -62912917800\zeta_3
    +692861040\zeta_4
    \right. \\
    &\left. +60688799856\zeta_5
    -176126400\zeta_6
    -43357047552\zeta_7
    -11028914503
    \right)\varepsilon^5 + O(\varepsilon^6).
\label{eq:fixed_point_res}
\end{align}
The eigenvalues of the stability matrix (\ref{eq:stability_matrix}) are given by
\begin{align}
    \nn
    \omega_1 ={}& 2\varepsilon
    +\frac{350}{9}\varepsilon^2
    +\frac{1}{27}\left(42768\zeta_3-17111\right)\varepsilon^3
    \\ \nn
    &
    +\frac{1}{486}\left(-104073120\zeta_3+1154736\zeta_4+23483520\zeta_5-30097997\right)\varepsilon^4
    \\ \nn
    &+\frac{1}{26244}\left(-139302312192\zeta_3^2+608160385008\zeta_3-8429922720\zeta_4
    \right.
    \\ &
    \left.-1010206077408\zeta_5+3170275200\zeta_6+780426855936\zeta_7+179305444721\right)\varepsilon^5 + O(\varepsilon^6),
\label{eq:omega_1}
\end{align}
\begin{align}
    \nn
    \omega_2 = {}&\frac{10}{3}\varepsilon
    +\frac{736}{27}\varepsilon^2
    -\frac{1}{243}\left(99193-335016\zeta_3\right)\varepsilon^3
    \\ \nn &
    -\frac{4}{2187}\left(127390617\zeta_3-1130679\zeta_4-54116100\zeta_5+48433174\right)\varepsilon^4
    \\ \nn
    &
    -\frac{1}{78732}\left(476877694464\zeta_3^2-2046115234008\zeta_3+27516373272\zeta_4
    \right.
    \\
    &\left.
    +4171933035072\zeta_5-19481796000\zeta_6-3152983710744\zeta_7-706355726657\right)\varepsilon^5 + O(\varepsilon^6).
\label{eq:omega_2}
\end{align}
In the measurement problem, where $n=1$, a more interesting situation arises.
At one-loop order, no infrared-stable fixed point exists in the region $\lambda_1 \neq \lambda_2$. However, for $\lambda_1 = \lambda_2=\lambda$, the order $\lambda^3$ term in the beta functions vanishes,
\begin{align}
\nn
\beta_1(\lambda, \lambda) = \beta_2(\lambda, \lambda) = -\varepsilon\lambda + 2\lambda^5 + 8\left(2 + 3\zeta_3\right)\lambda^7 - \left(229 + 36\zeta_3 + 660\zeta_5\right) \frac{\lambda^9}{3}
\\
+ \left(-\frac{2936}{9} + \frac{39428}{3}\zeta_3 - 2016\zeta_3^2 + 24\zeta_4 - 26320\zeta_5 + 14490\zeta_7\right)\lambda^{11} + O(\lambda^{13}).
\label{eq:beta_in_1}
\end{align}
Consequently, the nontrivial fixed point is determined by the balance between the canonical term and the two-loop contribution, implying $\lambda_*^2=O(\sqrt{\varepsilon})$. 
We therefore seek the symmetric fixed point as an expansion in powers of \(\sqrt{\varepsilon}\), following Ref. \cite{WieseDasNahum2026}. 
For the fixed point we obtain
\begin{align}\label{lambda*}
\nn
&\lambda_1^{*2} = \lambda_2^{*2} = {\frac{\varepsilon^{1/2}}{\sqrt{2}}} + \varepsilon (-2 - 3\zeta_3) + \frac{\varepsilon^{3/2}}{24\sqrt{2}} \left(709 + 1476\zeta_3 + 1080\zeta_3^2 + 660\zeta_5\right) 
\\& \quad
+ \varepsilon^2 \Bigg[ -\frac{1999}{9} - 765\zeta_3^2 - 432\zeta_3^3 - \frac{3}{2}\zeta_4 + \zeta_3\left(-\frac{9523}{6} - 495\zeta_5\right) + 1315\zeta_5 - \frac{7245}{8}\zeta_7 \Bigg] + O(\varepsilon^{5/2}).
\end{align}
The eigenvalues of the stability matrix (\ref{eq:stability_matrix}) are 
\begin{align}
\nn
\omega_1 ={}& 4\varepsilon + 4\sqrt{2}\,(2 + 3\zeta_3)\,\varepsilon^{3/2}
+ \left(-\frac{517}{3} - 300\zeta_3 - 216\zeta_3^2 - 220\zeta_5\right)\varepsilon^2
\\ \nn &
+ \frac{1}{\sqrt{2}}\Big(2534 + 28545\zeta_3 + 6444\zeta_3^2 + 4536\zeta_3^3 + 36\zeta_4
\\& \hspace{4.0cm}
- 34640\zeta_5 + 7260\zeta_3\zeta_5 + 21735\zeta_7\Big)\varepsilon^{5/2} + O(\varepsilon^3),
\label{eq:omega1_1}
\end{align}
\begin{align}
   \nn
    \omega_2 ={}& \frac{2\sqrt{2}}{3}\,\varepsilon^{1/2}
    + \left(\frac{283}{54} - 4\zeta_3\right)\varepsilon
    + \frac{1}{243\sqrt{2}}\Big(11239 + 25218\zeta_3 + 14580\zeta_3^2 + 8910\zeta_5\Big)\varepsilon^{3/2} 
    \\ \nn &
    - \Bigg(\frac{27577789}{34992} + 1216\zeta_3^2 + 576\zeta_3^3 + 6\zeta_4
    + \frac{153391}{54}\zeta_3 
    \\ & \hspace{6cm}
    + 660\zeta_3\zeta_5
    - \frac{106945}{54}\zeta_5 + \frac{2415}{2}\zeta_7\Bigg)\varepsilon^{2} + O(\varepsilon^{5/2}).
\label{eq:omega2_1}
\end{align}

\subsection{Anomalous field dimensions}
For \(n=0\), both fields have the same anomalous dimension on the symmetric line,
\begin{align}
    \nn
    \gamma_{\Phi_{\alpha}}(\lambda, \lambda) =
    {}&
    \gamma_{\Phi_{\alpha \beta}}(\lambda, \lambda) =
    -\frac{1}{6}\lambda^2 + \frac{1}{108}\lambda^4
    + \left(\frac{11365}{7776} - \frac{5}{6}\zeta_3\right)\lambda^6
    \\ \nn &
    + \left(\frac{3221}{192} + \frac{1507}{108}\zeta_3 + \frac{7}{2}\zeta_4 - \frac{290}{9}\zeta_5\right)\lambda^8 
    \\ \nn &
    + \Bigg(-\frac{1947808895}{5038848} + \frac{387055}{15552}\zeta_3
    + \frac{445}{9}\zeta_3^2
    \\& \hspace{3.5cm}
    - \frac{47759}{864}\zeta_4 
+ \frac{1967197}{2592}\zeta_5 + \frac{875}{72}\zeta_6 - \frac{7497}{16}\zeta_7\Bigg)\lambda^{10} + O(\lambda^{12}).
\label{eq:lambda_series}
\end{align}
The anomalous dimensions at the fixed point are ($\eta=2\gamma_\Phi^*$)
\begin{align}
    \nn
    \gamma_{\Phi_{\alpha}}(\lambda^*,\lambda^*) = 
    {}&
    \gamma_{\Phi_{\alpha\beta}}(\lambda^*,\lambda^*) = -\frac{1}{3}\varepsilon + \frac{176}{27}\varepsilon^2 + \left(-\frac{40967}{243} + \frac{376}{3}\zeta_3\right)\varepsilon^3
    \\ \nn &
    + \left(\frac{2288032}{2187} - \frac{1401532}{81}\zeta_3 + 188\zeta_4 + \frac{19520}{9}\zeta_5\right)\varepsilon^4
    \\ \nn &
    + \Bigg(\frac{24637902787}{78732} + \frac{1278459650}{729}\zeta_3 - \frac{2610640}{9}\zeta_3^2 - \frac{700766}{27}\zeta_4
    \\ & \hspace{3cm}
    - \frac{135316456}{81}\zeta_5 + \frac{48800}{9}\zeta_6 + 1224062\zeta_7\Bigg)\varepsilon^5 + O(\varepsilon^6).
\label{eq:gamma_expansion}
\end{align}
As argued in Ref.~\cite{WieseDasNahum2026}, both  anomalous field dimensions vanish to all orders in perturbation theory in the replica limit \(n\to1\) on the symmetric line. Our calculation verifies this identity to five loops,
\begin{equation}
\gamma_{\Phi_{\alpha}}(\lambda^*,\lambda^*) = \gamma_{\Phi_{\alpha\beta}}(\lambda^*,\lambda^*) = 0.
\end{equation}

\subsection{Anomalous mass   dimensions}
The matrix of anomalous dimensions for the two mass parameters $r_1$ and $r_2$ is calculated using Eq.~(\ref{eq:anomalous_dimensions_composite})\footnote{The full matrix can be found in the supplementary materials.}. The anomalous dimensions  are given by the eigenvalues of this matrix. The critical exponent is then obtained at the critical point as
\begin{equation}
    \frac{1}{\nu_i} = 2 + \gamma_{r_i}(\lambda^*, \lambda^*),
\end{equation}
where $i \in \{ s, a, T, M \}$ corresponds to the different correlation-length exponents.

In the replica limit \(n\to0\), the two inverse correlation-length exponents at the symmetric fixed point are given by
\begin{align}
    \nn
    \frac{1}{\nu_{\rm s}} = {}& 2 - \frac{10}{3}\varepsilon + \frac{1946}{27}\varepsilon^2
    + \frac{1}{243}\left(-480551 + 324000\zeta_3\right)\varepsilon^3
    \\ \nn &
    + \frac{1}{4374}\left(106926923 - 779621328\zeta_3 + 8748000\zeta_4 + 77487840\zeta_5\right)\varepsilon^4
    \\ \nn &
    + \frac{1}{78732}\Big(203782051831 + 1427324921136\zeta_3 - 234080663616\zeta_3^2 - 21049775856\zeta_4
    \\ & \hspace{1.8cm}
    - 1243257517440\zeta_5 + 3486952800\zeta_6 + 902487594960\zeta_7\Big)\varepsilon^5 + O(\varepsilon^6).
\label{eq:nu_s}
\end{align}
\begin{align}
    \nn
    \frac{1}{\nu_{\rm a}} = {}& 2 - \frac{16}{3}\varepsilon + \frac{3338}{27}\varepsilon^2
    + \frac{2}{243}\left(-429679 + 258228\zeta_3\right)\varepsilon^3
    \\ \nn &
    + \frac{1}{4374}\left(232022663 - 1283950008\zeta_3 + 13944312\zeta_4 + 136391040\zeta_5\right)\varepsilon^4
    \\ \nn &
    + \frac{1}{39366}\Big(150914062835 + 1191680620452\zeta_3 - 189420444000\zeta_3^2 - 17333325108\zeta_4
    \\ & \hspace{1.8cm}
    - 1030719227616\zeta_5 + 3068798400\zeta_6 + 744601040316\zeta_7\Big)\varepsilon^5 + O(\varepsilon^6).
\label{eq:nu_a}
\end{align}
At $n=0$, ``$\mathrm{s}$'' preserves the enlarged symmetry and ``$\mathrm{a}$'' breaks it.

In the replica limit \(n\to1\),  the thermal  critical exponent  receives no  correction, so the corresponding inverse correlation-length exponent remains \(1/\nu_{\rm T}=2\). The   inverse correlation-length exponent associated with   measurements  is  
\begin{eqnarray}
    \nn
    \frac{1}{\nu_{\rm M}} &= {}&2 -\sqrt{2}\varepsilon^{1/2} + \frac{1}{2}\left(11 + 12\zeta_3\right)\varepsilon
    - \frac{829 + 1692\zeta_3 + 1080\zeta_3^2 + 660\zeta_5}{12\sqrt{2}}\,\varepsilon^{3/2}
    \\ \nn & &
    + \frac{1}{48}\Big(27017 + 163400\zeta_3 + 81216\zeta_3^2 + 41472\zeta_3^3 + 432\zeta_4
    \\ && \hspace{5cm}
    - 123320\zeta_5 + 47520\zeta_3\zeta_5 + 86940\zeta_7\Big)\varepsilon^2 + O(\varepsilon^{5/2}).\qquad 
\label{eq:nu_m}
\end{eqnarray}

\section{Composite operators and multifractal exponents}
\label{s:composite}
In Ref.~\cite{WieseDasNahum2026},   multifractal exponents $\Delta_l$ were calculated to one-loop order.
They are defined as 
\be\label{eq:momentgeneral}
{\mathbb{E}\langle  S(x)S(y)\rangle _M^l}
\sim |x-y|^{-2 \Delta_l},
\ee
where $S$ is the magnetization in the microscopic model, $l$ the moment, and $M$ is the average at fixed measurement outcomes. 
In the replica formalism,
\be\label{eq:momentgeneral2}
{\mathbb{E}\langle S(x)S(y)\rangle _M^l}
=
\lim_{n\to 1} \langle  \left( S_1 S_2\cdots S_l \right) (x)
\left( S_1 S_2\cdots S_l \right) (y) \rangle .
\ee
According to \cite{WieseDasNahum2026}, the leading operators with the same symmetry 
properties are 
\begin{align}
\mathcal{O}_{2k-1} & = [\Phi_1(x)\Phi_{2,3}(x) ... \Phi_{2k-2,2k-1}(x)]_{S},
\\
\mathcal{O}_{2k} & = [\Phi_{1,2}(x) ... \Phi_{2k-1,2k}(x)]_S,
\end{align}
for $l=2k-1$  and $l = 2k$ respectively.
The square brackets ${[\cdots]_{S}}$ indicate symmetrization  over all possible ways of assigning the indices $1,2, \ldots, l$ to the operators inside the brackets. An explicit example is
\be
\mathcal{O}_3 = \Phi_1 \Phi_{23} + \Phi_2 \Phi_{13} + \Phi_3  \Phi_{12}.
\ee
The multiscaling exponents $\Delta_l$ are the scaling dimensions of the $\mathcal{O}_l$.
The emergent ${\mathcal{G}_n^+ = \mathbb{Z}_2^n\rtimes S_{n+1}}$ symmetry at the fixed point  combines $\mathcal{O}_{2k-1}$ and $\mathcal{O}_{2k}$ into the same multiplet.
As a consequence, $\Delta_{2k-1}=\Delta_{2k}$, which was numerically checked in dimension $d=2$ in \cite{WieseDasNahum2026}.

For $4<d<6$, i.e.\ the range addressed by the RG, the scaling dimension of the magnetization is    its mean-field value, s.t.
\begin{align}\label{eq:mfexpts}
\Delta_{2k-1} = \Delta_{2k} 
= k \Delta_\text{Ising}^n + \delta \Delta_{2k}, \qquad \Delta_\text{Ising}^{n=1} = \frac{d-2}{2}. 
\end{align}
In \cite{WieseDasNahum2026} it was shown to leading order and at $n=1$ that 
\be
\delta \Delta_{2k}  = 
-k (k-1)\sqrt{2}\varepsilon^{1/2} + \ldots.
\ee
Here, we  extend these calculations to three-loop order,
computing the corresponding renormalization factors for the
composite operators. This requires evaluating new diagram
topologies that do not arise in the renormalization of the
scalar $\varphi^3$ theory considered in
Ref.~\cite{KompanietsPikelner2021}. These calculations were carried out in the minimal subtraction (MS) scheme using integration-by-parts (IBP) reduction, with the aid of the \texttt{LiteRed2} library \cite{Lee2013}.

The renormalization of composite operators is performed according to Eq.~(\ref{eq:mixing_matrix}).  We consider the set of operators $\{\mathcal{O}_1, \dots, \mathcal{O}_{2k-1}, \mathcal{O}_{2k}, \dots\}$. Owing to the index structure of these operators, no mixing between them occurs;   the mixing matrix $Q$ for the composite operators $\mathcal{O}$  is diagonal, and the renormalization of the composite operators is multiplicative.
The diagonal elements of the renormalization matrix are\footnote{The full expressions can be found in the supplementary material.}
\begin{equation}
\begin{aligned}
Q_{O_{2k}} ={}& 1 - \frac{k(k-1)}{\varepsilon}\lambda_2^2 - \frac{k(k-1)}{24\varepsilon^2} \Big[ 6\varepsilon\lambda_1^4 + 6(\varepsilon-2)\lambda_1^3\lambda_2 + (6-7\varepsilon)\lambda_1^2\lambda_2^2 \\
&+ \left( -6(2k^2 - 2k - 2 + n) + \varepsilon(40k + 5n - 78) \right)\lambda_2^4 \Big] + \dots,
\end{aligned}
\label{eq:Q_O2k}
\end{equation}
\begin{equation}
\begin{aligned}
Q_{O_{2k-1}} ={}& 1 - \frac{k-1}{\varepsilon}\left[ \lambda_1^2 + \lambda_1\lambda_2 + (k-2)\lambda_2^2 \right] \\
&+ \frac{k-1}{72\varepsilon^2} \Big\{ -2\lambda_1^4 \left[ 6(n - 3k - 2) + \varepsilon(18k - 7n + 8) \right] \\
&\quad + \lambda_1^3\lambda_2 \left[ 6(18k + 5n - 34) + \varepsilon(-126k - 11n + 250) \right] \\
&\quad + \lambda_1^2\lambda_2^2 \left[ 6(12k^2 - 33k + 2n + 20) + \varepsilon(-69k - 38n + 196) \right] \\
&\quad + \lambda_1\lambda_2^3 \left[ 6(12k^2 - 36k + n + 22) + \varepsilon(-144k + 5n + 278) \right] \\
&\quad - 3(k-2)\lambda_2^4 \left[ -6(2k^2 - 6k + n + 2) + \varepsilon(40k + 5n - 118) \right] \Big\} + \dots \, .
\end{aligned}
\label{eq:Q_O2k_minus_1}
\end{equation}
On the symmetric line $\lambda_1 = \lambda_2 = \lambda$, these expressions simplify to
\begin{align}
    \nn
    Q_{\mathcal{O}_{2k}}(\lambda,\lambda)
    = {}& Q_{\mathcal{O}_{2k-1}}(\lambda,\lambda)
    =1-\frac{(k-1)k}{\varepsilon}\lambda^2
    \\ \nn &
    +\lambda^4\left[-\frac{(k-1)k(40k+5n-73)}{24\varepsilon}
    +\frac{(k-1)k(2k^2-2k+n-1)}{4\varepsilon^2}
    \right]
    \\ \nn &
    +\lambda^6\Bigg[
    -\frac{(k-1)k}{324\varepsilon}
    \Big(2160k^2 + 6k(48n\zeta_3+31n-48\zeta_3-1207) + n^2
    \\ \nn & \hspace{1.5cm}
    -144n\zeta_3
    +472n-720\zeta_3+4693 \Big)
    \\ \nn &
    +\frac{(k-1)k}{216\varepsilon^2}
    \Big(
    360k^3+9k^2(5n-113)+k(75n+537)
    +25n^2-38n-131
    \Big)
    \\ &
    -\frac{(k-1)k}{12\varepsilon^3}
    \Big(
    2k^4-4k^3+k^2(3n-1)-3k(n-1)+(n-1)^2
    \Big)
    \Bigg] + O(\lambda^8).
\end{align}
At the fixed point, the scaling dimensions of the composite operators are  
\begin{equation}
    \Delta_{\mathcal{O}_{2k}}= k\frac{d-2+\eta}{2} - \gamma_{Q_{\mathcal{O}_{2k}}}, \qquad  \Delta_{\mathcal{O}_{2k-1}} = k\frac{d-2+\eta}{2} - \gamma_{Q_{\mathcal{O}_{2k-1}}},
    \label{eq:deltaO}
\end{equation}
where the anomalous dimension $\gamma_{\mathcal{O}_i}$ is determined from Eq.~(\ref{eq:anomalous_dimensions_det}) as
\begin{equation}
    \gamma_{Q_{\mathcal{O}_i}}(\lambda_1, \lambda_2) =     \left(\beta_1(\lambda_1,\lambda_2)\partial_{\lambda_1} +\beta_2(\lambda_1,\lambda_2)\partial_{\lambda_2} \right) \ln Q_{\mathcal{O}_i} = - (\lambda_1\partial_{\lambda_1} + \lambda_2\partial_{\lambda_2}) Q_{\mathcal{O}_i}^{(1)} .
\label{eq:anomalous_Q_dimension}
\end{equation}
On the symmetric line $\lambda_1 = \lambda_2 = \lambda$, this yields
\begin{align}
    \nn
    \gamma_{Q_{\mathcal{O}_{2k}}}(\lambda, \lambda) = \gamma_{Q_{\mathcal{O}_{2k-1}}}(\lambda, \lambda) = {}&  2\lambda^2(k-1)k
    +\frac{\lambda^4}{6}(k-1)k(40k+5n-73)
    \\ \nn &
    +\frac{\lambda^6}{54}(k-1)k
    \Big( 2160k^2 +6k(48n\zeta_3+31n-48\zeta_3-1207)
    \\ & \hspace{1.3cm}
    +n^2-144n\zeta_3+472n-720\zeta_3+4693 \Big) + O(\lambda^8).
\end{align}
At \(n=1\), the fixed point \(\lambda_1^{*2}=\lambda_2^{*2}\) appears first in two loops, with the leading term of order \(\varepsilon^{1/2}\), and is known to five loops. i.e.\ order
\(\varepsilon^2\). Since the anomalous dimensions of the composite operators start at order  \(\lambda^2\), their leading one-loop term
requires a fixed point at  two loops, while the three-loop term requires a
 fixed  point at four loops. Thus, with the available fixed-point data, the anomalous dimensions 
composite-operators at \(n=1\)   can be evaluated at most to
four loops. Extending the $\varepsilon$ expansion to fifth order   requires a six-loop calculation of the fixed point.
Meanwhile, at \(n=0\) the fixed point arises already at one loop, and is known to order \(\varepsilon^5\). Consequently, for \(n=0\), we get anomalous dimensions to order $\varepsilon^3$.

We observe that the factor $k(k-1)$ appears naturally; it stems from the possibilities to choose $2$ out of $k$ fields. 
For fixed \(k\) and sufficiently small coupling, the anomalous dimension \(\gamma_{Q_{O_{2k}}}\) is a convex function of \(k\). Consequently, according to Eq.~\eqref{eq:deltaO}, the scaling dimensions \(\Delta_{O_{2k}}\) are concave.

\section{Results and  Resummation}
\label{Results and  Resummation}

In this section, we present the numerical values of the \(\varepsilon\)-expansion  for the  renormalization group (RG) functions and discuss the ensuing series for several values of \(n\) and their potential comparison with numerical simulations.

To the best of our knowledge, only two previous studies~\cite{Green1985,YeoMooreAspelmeier2005} have reported three-loop results for the $\varepsilon$-expansion at $n=0$ and $\lambda_1=0$. In Ref.~\cite{YeoMooreAspelmeier2005}, it was conjectured that the series should be alternating and therefore suitable for Borel resummation. However, already at the third order they do not exhibit the expected  factorial growth with alternating signs. Our four- and five-loop results make this point even more clearly.  For illustration, let us begin with the expression for the $\beta$-function ($\lambda_1=0,\, \lambda_2=\lambda$),
\begin{equation}
    \beta(\lambda) =
    -\varepsilon\lambda
    + \lambda^3
    + 7.4444\,\lambda^5
    + 117.1993\,\lambda^7\mathbf{
    - 2889.4415\,\lambda^9
    + 2966.1165\,\lambda^{11}}
    + O(\lambda^{13}).
\label{eq:6.1}
\end{equation}
Its fixed point, the anomalous dimension of the field, and the correlation-length critical exponent are given by
\begin{align}
\nn
    \lambda^{*2} &\approx \varepsilon - 7.4444 \varepsilon^2 - 6.3598 \varepsilon^3 \mathbf{+ 5189.0147 \varepsilon^4 - 184220.2207 \varepsilon^5} + O(\varepsilon^6);
\vphantom{\frac{1}{\nu_s}} \\ \nn
    \gamma_{\Phi_{\alpha\beta}} &\approx -0.3333 \varepsilon + 2.5185 \varepsilon^2 + 3.0554 \varepsilon^3 \mathbf{- 1750.0602 \varepsilon^4 + 61610.7887 \varepsilon^5} + O(\varepsilon^6);
\vphantom{\frac{1}{\nu_s}} \\
    \frac{1}{\nu}  &\approx 2 - 3.3333 \varepsilon + 32.0741 \varepsilon^2 -57.3382 \varepsilon^3 \mathbf{- 16833.6257 \varepsilon^4 + 637446.7838 \varepsilon^5} + O(\varepsilon^6).
     \label{eq:6.2}
\end{align}
The $\varepsilon$-expansions \eqref{eq:6.2}
agree with Ref.~\cite{YeoMooreAspelmeier2005} through
$O(\varepsilon^3)$,  accounting for the different
convention $d=6-\epsilon$ used there, with
$\epsilon=2\varepsilon$.

The first three loop coefficients of the $\beta$-function
are all positive, whereas the four-loop coefficient changes
sign and increases strongly in magnitude. At five loops,
the coefficient changes sign once again, while its magnitude
remains almost unchanged. This leads to a dramatic change
in the behavior of the $\varepsilon$-expansions of the
fixed-point coupling and the critical exponents.

A possible explanation for this behavior is the competition
between different instanton solutions. In the replica
formulation of the spin-glass model, the saddle-point
equations may admit several classes of solutions characterized
by different symmetry properties in replica space.
In particular, both replica-symmetric solutions and solutions
with broken replica symmetry may contribute to the large-order
behavior of the perturbative series.

In the presence of several instanton solutions, the large-order
behavior of the perturbative coefficients may be represented
schematically as
\begin{equation}
    c_k \sim \sum_i C_i\,(-a_i)^k\,k!\,k^{b_i},
    \label{eq:instanton_asymptotics}
\end{equation}
where the parameters $a_i$ are determined by the corresponding
instanton actions, while the prefactors $C_i$ and the
exponents $b_i$ depend on the fluctuation spectra around
the respective saddle points. Depending on the signs and
relative magnitudes of these contributions, their superposition
may lead to a nontrivial pattern of signs and substantial
cancellations at intermediate orders.

In particular, a contribution that is subdominant in the
asymptotic regime may nevertheless dominate at low orders.
As the perturbative order increases, the relative importance
of different contributions may change, resulting in a crossover
from a constant-sign to a sign-alternating behavior.
Such a scenario could account for the abrupt increase in
the magnitude of the four-loop coefficient and the relatively
small change in magnitude at five loops.

The available five-loop
results are insufficient to establish whether the observed
behavior reflects the onset of the asymptotic regime or is
merely a preasymptotic effect. A definitive conclusion would
require extending the perturbative calculations to higher
loop orders as well as performing a comprehensive instanton
analysis.

Coming back to our two-charge model with $\lambda_1$ and $\lambda_2$, we present the numerical values of the series for the cases $n=0$ and $n=1$.
At the fixed point for \(n=0\), using Eqs.~\eqref{eq:fixed_point_res}, \eqref{eq:gamma_expansion}, \eqref{eq:nu_s}, \eqref{eq:nu_a} we find
\begin{align}
\nn
    & \lambda_1^{*2} = \lambda_2^{*2} \approx   2\varepsilon - 38.8889\,\varepsilon^2 + 121.0141\,\varepsilon^3
    + 103002.4320\,\varepsilon^4 - 8869240.7250\,\varepsilon^5 + O(\varepsilon^{6});
\vphantom{\frac{1}{\nu_s}} \\ \nn
  &  \gamma_{\Phi_\alpha}(\lambda^*, \lambda^*) = \gamma_{\Phi_{\alpha\beta}}(\lambda^*, \lambda^*) \approx -0.3333\,\varepsilon + 6.5185\,\varepsilon^2 - 17.9307\,\varepsilon^3
     \qquad   \\  \label{eq:76bis}
    & \qquad \qquad \qquad\qquad \qquad\qquad- 17300.3729\,\varepsilon^4 + 1481309.0519\,\varepsilon^5 + O(\varepsilon^{6});
\vphantom{\frac{1}{\nu_s}} \\ \nn
 &   \frac{1}{\nu_s} \approx  2 - 3.3333\,\varepsilon + 72.0741\,\varepsilon^2 - 374.8336\,\varepsilon^3
    - 169274.0788\,\varepsilon^4 + 15024315.1287\,\varepsilon^5 + O(\varepsilon^{6});
\\
&    \frac{1}{\nu_a} \approx 2 - 5.3333\,\varepsilon + 123.6296\,\varepsilon^2 - 981.6811\,\varepsilon^3
    -264023.4110 \,\varepsilon^4 + 24794974.2865 \,\varepsilon^5 + O(\varepsilon^{6}).
\label{eq:76}
\end{align}
For the fixed point at \(n=1\), using Eqs.~\eqref{lambda*}, \eqref{eq:nu_m} we obtain
\begin{align}
    \nn
    \lambda_1^{*2} = \lambda_2^{*2} \approx 0.7071 \varepsilon^{1/2}
    -5.6062 \varepsilon
    +
    139.3043 \varepsilon^{3/2}
    -4153.9374 \varepsilon^2 + O(\varepsilon^{5/2});
\vphantom{\frac{1}{\nu_s}} \\
    \frac{1}{\nu_M} \approx 
    2 - 1.4142\,\varepsilon^{1/2} + 12.7123\,\varepsilon - 300.9793\,\varepsilon^{3/2}
    +9006.4336 \,\varepsilon^2 + O(\varepsilon^{5/2}).
\label{eq:77}
\end{align}
As in Eqs.~\eqref{eq:6.1}, \eqref{eq:6.2}, \eqref{eq:76bis}, \eqref{eq:76}, \eqref{eq:77}
the series displays an irregular behavior with respect to sign alternation, together with the sharp growth of fourth- and fifth-order coefficients as compared to the first three. Consequently, resummation at the fixed points of interest cannot be performed. An instanton analysis is needed to clarify this behavior.

\begin{table}[H]
    \centering
    \small
    \renewcommand{\arraystretch}{1.35}
    \setlength{\tabcolsep}{6pt}
    \begin{tabular}{c l l}
        \hline
        \(k\) &
        \({n=0}\) &
        \({n=1}\) \\
        \hline
        \(2\) &
        \(8\varepsilon - 146.2222\,\varepsilon^2 - 681.5333\,\varepsilon^3 + O(\varepsilon^{4})\) &
        \(2.8284\,\varepsilon^{1/2} - 20.4247\,\varepsilon  + 507.8972\,\varepsilon^{3/2} + O(\varepsilon^{2})\) \\
        \(3\) &
        \(24\varepsilon - 278.6667\,\varepsilon^2 - 5411.8820\,\varepsilon^3 + O(\varepsilon^{4})\) &
        \(8.4853\,\varepsilon^{1/2} - 41.2740\,\varepsilon + 1353.6369\,\varepsilon^{3/2} + O(\varepsilon^{2})\) \\
        \(4\) &
        \(48\varepsilon - 237.3333\,\varepsilon^2 - 9878.3282\,\varepsilon^3 + O(\varepsilon^{4})\) &
        \(16.9706\,\varepsilon^{1/2} - 42.5481\,\varepsilon + 2706.5757\,\varepsilon^{3/2} + O(\varepsilon^{2})\) \\
        \(5\) &
        \(80\varepsilon + 137.7778\,\varepsilon^2 - 2088.1540\,\varepsilon^3 + O(\varepsilon^{4})\) &
        \(28.2843\,\varepsilon^{1/2} - 4.2468\,\varepsilon + 5075.4814\,\varepsilon^{3/2} + O(\varepsilon^{2})\) \\
        \(6\) &
        \(120\varepsilon + 1006.6667\,\varepsilon^2  + 37631.3583\,\varepsilon^3 + O(\varepsilon^{4})\) &
        \(42.4264\,\varepsilon^{1/2} + 93.6298\,\varepsilon + 9308.5330\,\varepsilon^{3/2} + O(\varepsilon^{2})\) \\
        \hline
    \end{tabular}
    \caption{Anomalous dimensions of composite operators (\ref{eq:anomalous_Q_dimension})
    \(\gamma_{Q_{\mathcal{O}_{2k}}}(\lambda^*,\lambda^*) = \gamma_{Q_{\mathcal{O}_{2k-1}}}(\lambda^*,\lambda^*)\)
    for \(k=2,\ldots,6\) at the fixed points for \(n=0\) and \(n=1\).}
    \label{tab:gamma_Q_2k}
\end{table}

Similarly, a direct comparison between the \(\varepsilon\)-expansion and the numerical simulations of multifractal exponents reported in Ref.~\cite{WieseDasNahum2026} is not possible.  
To make our point, we show   in Table~\ref{tab:gamma_Q_2k}, the   series for different values of $k$. In all cases, the currently available series exhibit an irregular   pattern: the coefficients alternate in sign for \(2\le k\le5\), while  for \(k=6\) all three coefficients are positive.
For \(n=0\), the sign pattern changes already at \(k=5\). These short  series do not establish the large-order behavior needed to guide a quantitative extrapolation to lower dimensions.
Whether the asymptotic structure will become more regular at higher orders remains an open question. If so, a comparison with the numerical data would become meaningful.

\section{Conclusions}
In this paper we calculated the anomalous dimensions of the cubic tensor theory to 5-loop order. 
It has three applications: spin glasses, spin glasses at the Nishimori line or the measurement problem of the Ising model in the high-temperature phase, and the critical point of measurements in the critical Ising model. 
What remains to be understood is its large-order behavior with a proper resummation of the perturbative series. 
Numerical simulations are equally welcome, especially to better explore the multifractal spectrum.

\section{AI statement}
All calculations in this work are done by humans, and the text is written by humans. AI was used to research the literature, occasionally help  non-native speakers with the formulation of a sentence, and check the final result for typos.

%\bibliography{citation,main}

\bibliographystyle{KAY-hyper}
\bibliography{citation}

\tableofcontents

\end{document}